\documentclass[10pt,twocolumn,letterpaper]{article}

\usepackage{cvm}

\cvmfinalcopy
\def\cvmPaperID{161}

\usepackage[T1]{fontenc}
\usepackage{times}
\usepackage{epsfig}
\usepackage{graphicx}
\usepackage{amsmath}
\usepackage{amssymb}
\usepackage[table]{xcolor}
\usepackage{booktabs}
\usepackage{multirow}
\usepackage{adjustbox}
\usepackage{enumitem}
\usepackage[ruled,linesnumbered]{algorithm2e}

\SetAlFnt{\footnotesize}
\SetAlCapFnt{\small}
\SetAlCapNameFnt{\small}
\SetAlCapHSkip{0pt}
\DontPrintSemicolon
\SetAlgoNlRelativeSize{-1}

\SetNlSty{algnumberstyle}{}{}

\SetCommentSty{algcommentstyle}

\usepackage{stfloats}
\usepackage[above,below]{placeins}
\usepackage{needspace}

\usepackage{xurl}

\usepackage[pagebackref=true,breaklinks=true,colorlinks,bookmarks=false]{hyperref}
\hypersetup{
    pdftitle={Joint Sampling and Grouping Optimization for Blue-Noise Ambient Occlusion with Occlusion-Point Reuse}
}
\ifcvmfinal
    \usepackage{orcidlink}
    \hypersetup{pdfauthor={Haojie Jin, Jierui Ren, Yanchen Zhang, Sheng Li}}
\else
    \hypersetup{pdfauthor={}}
\fi
\renewcommand{\eqref}[1]{Eq.~(\ref{#1})}
\newcommand{\figref}[1]{Fig.~\ref{#1}}
\newcommand{\secref}[1]{Sec.~\ref{#1}}
\newcommand{\tabref}[1]{Tab.~\ref{#1}}
\newcommand{\algref}[1]{Alg.~\ref{#1}}
\newcommand{\appref}[1]{App.~\ref{#1}}
\newcommand{\cosangle}[2]{\langle #1,#2\rangle}

\definecolor{rankFirst}{RGB}{255,153,153}
\definecolor{rankSecond}{RGB}{255,204,153}
\definecolor{rankThird}{RGB}{255,248,173}
\DeclareRobustCommand{\captionkey}[2]{{\setlength{\fboxsep}{1pt}\colorbox{#1}{\strut #2}}}

\newcommand{\keywords}[1]{{\bf \emph{Keywords: #1}}}
\newcommand{\authoremail}[1]{\href{mailto:#1}{\nolinkurl{#1}}}

\begin{document}

\title{Joint Sampling and Grouping Optimization for\\
Blue-Noise Ambient Occlusion with Occlusion-Point Reuse}

\author{%
    Haojie Jin\,\orcidlink{0009-0007-7899-3603}\qquad
    Jierui Ren\,\orcidlink{0009-0000-3556-4402}\qquad
    Yanchen Zhang\,\orcidlink{0009-0007-2333-6294}\qquad
    Sheng Li\,\orcidlink{0000-0002-8901-2184}\thanks{Corresponding author.}\\
    {\normalsize Peking University, Beijing, China}\\
    {\small\hypersetup{urlcolor=black}%
     \authoremail{jhj@pku.edu.cn}\quad
     \authoremail{2201112464@stu.pku.edu.cn}\quad
     \authoremail{xy_zml@foxmail.com}\quad
     \authoremail{lisheng@pku.edu.cn}}
}

\maketitle

\begin{abstract}
Occlusion-point reuse improves the sampling efficiency of ray-traced ambient occlusion (AO) by sharing traced occluders among neighboring pixels.
The resulting correlations can produce block-like artifacts that persist through denoising, even with blue-noise input samples.
We present a blue-noise generation method that jointly optimizes sample-set placement and pixel grouping.
Our key insight is that noise after reuse depends on both the similarity of complete shared sample sets and the arrangement of the pixels that share them.
We formulate spatial and temporal energies based on shared-set similarity in the AO sampling domain and minimize them by alternating value and grouping swaps.
The resulting resources are generated offline and used directly by the existing reuse estimator.
Compared with fixed-group reuse using spatiotemporal blue noise, our method reduces block-like artifacts, lowers perceptual error, and produces cleaner denoised results.
Camera-motion comparisons show less visible flicker with and without temporal accumulation.
These gains are achieved with the same primary-ray budget and comparable AO-pass GPU cost.
\end{abstract}


\section{Introduction}
\label{sec:introduction}

Ambient occlusion (AO) enhances the perception of shape and contact through local visibility. Classic screen-space methods estimate AO efficiently from a single depth layer~\cite{SSAO08,GTAO16}, while stochastic-depth methods also capture occluded geometry~\cite{RTSDAO24,SDAO21}. Ray-traced AO queries scene geometry directly, allowing it to account for occluders missing from these depth representations, including geometry outside the camera view. Even with hardware acceleration, however, tracing enough rays for clean AO remains costly within a real-time frame budget. The limited ray counts available in practice often leave visible sampling noise.

Occlusion-point reuse~\cite{OccReuse26} makes better use of each ray by sharing first-hit occluder samples among neighboring pixels and re-evaluating their contributions at each receiver. The original method combines fixed pixel groups with spatiotemporal blue noise (STBN)~\cite{STBN22}. Sharing improves sampling efficiency, but also couples the errors of pixels that use the same candidates. This coupling means that blue-noise input samples do not necessarily produce blue-noise error after reuse; compact groups can instead produce block-like artifacts. These coherent residuals can resemble shading structure and persist through denoising, a difficulty also encountered in other sample-reuse settings~\cite{ConditionalRIS23,STFReuse25}.

Our key insight is that the noise after reuse depends on both the similarity of complete shared sample sets and the arrangement of pixels that share them. Fixed groups retain a regular sharing pattern, while random grouping ignores the similarity between shared sample sets. We therefore optimize sample-set placement and pixel grouping jointly to shape the noise after reuse.

Building on this insight, we propose a reuse-aware blue-noise generation method that compares complete sets in the AO sampling domain. Spatial and temporal energies discourage similar sets at neighboring pixels and at the same pixel across nearby frames. The optimization alternates between exchanging sample sets and adjusting group membership under a common objective. The resulting sampling and grouping resources are generated offline and used directly by the existing occlusion-point reuse estimator, without additional rays or runtime optimization.

In summary, our contributions are:
\begin{itemize}[topsep=2pt,itemsep=2pt,parsep=0pt,partopsep=0pt]
    \item A spatial and temporal blue-noise energy model for occlusion-point reuse, based on the similarity of complete shared sample sets in the AO sampling domain.
    \item An alternating optimization strategy that jointly determines sample-set placement and pixel grouping through value and grouping swaps.
    \item Improved AO visual quality over fixed-group STBN reuse: fewer block-like artifacts, cleaner denoised results, and less visible flicker under camera motion, at the same primary-ray budget and comparable AO-pass GPU cost.
\end{itemize}

\section{Related Work}
\label{sec:related}
\subsection{Ambient Occlusion}

Screen-space methods approximate AO from the geometry represented in a depth buffer. Horizon-based AO~\cite{HBAO08} estimates the occluded portion of the hemisphere from horizon angles, while ground-truth ambient occlusion~\cite{GTAO16} reformulates the integration to retain cosine weighting under a height-field model. Stochastic-depth AO~\cite{SDAO21} stores multiple randomly sampled depth layers to include occluded geometry, and subsequent work accelerates their generation using hardware ray tracing~\cite{RTSDAO24}. These methods provide efficient approximations, but their visibility estimates remain limited by the geometry captured in the depth representation. Missing occluders can therefore produce incomplete or view-dependent occlusion.

Ray-traced AO evaluates visibility directly against scene geometry and can therefore include occluders absent from screen-space representations. To make better use of each ray, Jin et al.~\cite{OccReuse26} formulate AO in the domain of first-hit occlusion points and reuse these samples across neighboring pixels through multiple importance sampling (MIS). Each receiver re-evaluates the shared candidates, allowing a traced ray to contribute to several AO estimates. Their practical implementation combines fixed pixel groups with STBN inputs. We retain this estimator and jointly optimize sample-set placement and pixel grouping.

\subsection{Sample Reuse}

Beyond AO, sample reuse has also been explored for reflections and general light transport. Stochastic screen-space reflections~\cite{SSR15} reuse ray hits across neighboring pixels, re-evaluating the receiving pixel's BRDF while retaining the source ray's sampling density in normalized importance weights. Occlusion-point reuse~\cite{OccReuse26}, in contrast, evaluates shared-point densities under the group's sampling distributions for MIS. ReSTIR~\cite{ReSTIR20} and ReSTIR GI~\cite{ReSTIRGI21} reuse light and path samples through spatial and temporal reservoir resampling for direct and indirect illumination.

Reuse also changes the structure of rendering error. Stachowiak and Uludag~\cite{SSR15} observe that regular $2\times2$ reuse produces block-shaped noise that interferes with temporal antialiasing; they mitigate this effect by spreading the receiving pixels and jittering their locations over time. For reservoir resampling, Sawhney et al.~\cite{ReSTIRMCMC24} reduce correlation artifacts by interleaving Markov chain Monte Carlo mutations with resampling. Conditional resampled importance sampling~\cite{ConditionalRIS23} enables a final-gather strategy that postpones reuse along light paths, reducing blotchy artifacts and improving denoising.

\subsection{Blue-Noise Sampling}

Blue-noise sampling shapes correlations between pixels to reduce low-frequency Monte Carlo error. Georgiev and Fajardo~\cite{BlueNoiseDither16} achieve this by coordinating per-pixel sample sequences through blue-noise dithering. Heitz et al.~\cite{ScreenSpaceSampler19} combine blue-noise error in screen space with low-discrepancy sequences at each pixel. Wolfe et al.~\cite{STBN22} extend this principle to STBN masks, preserving spatial blue noise in each frame while producing temporal blue noise along each pixel's sequence. Their vector-valued construction provides the basis for our spatial and temporal energies.

Sampling patterns can also target perceptual and reconstruction objectives. Chizhov et al.~\cite{PerceptualMC22} optimize rendering error using a model of visual perception. Donnelly et al.~\cite{FAST24} introduce filter-adapted spatiotemporal sampling (FAST), deriving an analytical post-filtering loss for a model class of integrands. The loss incorporates the chosen spatial and temporal filters, tailoring sampling patterns to reconstruction in applications such as AO. We focus on the correlations introduced by spatial sharing of occlusion samples. Our energy models the shared sampling inputs without prescribing a reconstruction filter; its temporal term controls how these inputs vary across frames.

Reuse also motivates sampling designs that account for sharing relationships. Shi and Xu~\cite{ReSTIRBN26} connect reservoir resampling to ordered blue-noise sampling and develop a blue-noise-driven spatiotemporal resampling scheme. Wronski et al.~\cite{STFReuse25} reduce correlated artifacts in stochastic texture filtering using sparse texel-sharing footprints that balance locality and uniform sample usage. They also adapt STBN generation by doubling the energy deposited at neighbors within each fixed $2\times2$ quad, encouraging diversity among shared samples. These footprint and mask designs highlight the importance of accounting for reuse-induced correlations. For occlusion-point reuse, our energy compares complete shared sample sets in the AO sampling domain. The same spatial and temporal objective guides their placement and pixel grouping, coupling sampling with sharing throughout optimization.

\section{Background}
\label{sec:background}
\subsection{Ray-Traced Ambient Occlusion}

At a shading point $\mathrm{x}$ with unit normal $\mathbf{n}_{\mathrm{x}}$, radius-limited AO measures the cosine-weighted visibility over the normal hemisphere:
\begin{equation}
 \mathrm{AO}(\mathrm{x})=\frac{1}{\pi}
 \int_{\Omega^+(\mathbf{n}_{\mathrm{x}})}
 V_R(\mathrm{x},\omega)\,
 \cosangle{\mathbf{n}_{\mathrm{x}}}{\omega}\,\mathrm{d}\omega,
 \label{eq:ao}
\end{equation}
where $\Omega^+(\mathbf{n}_{\mathrm{x}})$ is the normal hemisphere and $V_R$ is one when no geometry blocks direction $\omega$ within radius $R$, and zero otherwise. We write $\cosangle{\mathbf{a}}{\mathbf{b}}=\max(0,\mathbf{a}\cdot\mathbf{b})$ for the clamped cosine between unit vectors. Thus, $\mathrm{AO}(\mathrm{x})=1$ denotes an unoccluded point.

Ray-traced AO estimates \eqref{eq:ao} by drawing directions from the cosine-weighted density $p_\Omega(\omega\mid\mathrm{x})=\cosangle{\mathbf{n}_{\mathrm{x}}}{\omega}/\pi$. For $M$ sampled directions $\omega_1,\ldots,\omega_M$, the Monte Carlo estimator is
\begin{equation}
 \widehat{\mathrm{AO}}_M(\mathrm{x})
 =\frac{1}{M}\sum_{j=1}^{M}V_R(\mathrm{x},\omega_j).
 \label{eq:ao-mc}
\end{equation}

\begin{figure*}[!tbp]
\centering
\includegraphics[width=\textwidth]{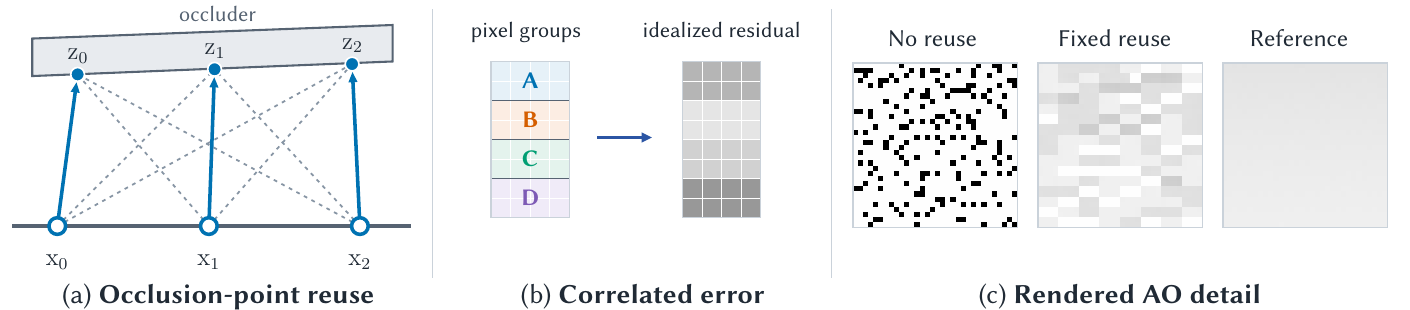}
\caption[Occlusion-point reuse and correlated noise.]{\textbf{Occlusion-point reuse and correlated noise.} (a) In a group of $m=3$ pixels, solid \textcolor[HTML]{0072B2}{blue rays} connect shading points $\mathrm{x}_i$ to their traced occluders $\mathrm{z}_i$; dashed connections indicate reuse at other receivers. (b) Colors identify four $4\times2$ pixel groups; uniform gray levels within each group illustrate shared errors under identical receiver responses. (c) Enlarged $32\times32$ AO crops compare no reuse and fixed-group reuse at 1 spp with the reference. Fixed reuse reduces pixel-scale fluctuations but introduces coherent, block-like patterns.}
\label{fig:reuse-correlation}
\end{figure*}

\subsection{Occlusion-Point Reuse}

Jin et al.~\cite{OccReuse26} propose reusing the first-hit points of AO rays as geometric samples that can be re-evaluated at neighboring shading points. Let $\mathcal{S}$ denote the scene surfaces, and let $\mathrm{Occ}(\mathrm{x},\mathrm{z})$ indicate whether $\mathrm{z}$ is the first intersection on the ray from $\mathrm{x}$ toward $\mathrm{z}$. Rewriting the occluded portion as a surface integral gives
\begin{equation}
 \begin{split}
 \mathrm{AO}(\mathrm{x})={}&1-\frac{1}{\pi}\int_{\mathcal{S}}
 \mathrm{Occ}(\mathrm{x},\mathrm{z})\,
 \cosangle{\mathbf{n}_{\mathrm{x}}}{\omega_{\mathrm{x}\to\mathrm{z}}}
 \\
 &\quad\cdot J_{\Omega\!\to\!\mathcal{S}}(\mathrm{x},\mathrm{z})\,
 \mathbb{I}_{\|\mathrm{x}-\mathrm{z}\|\le R}\,\mathrm{d}\mu(\mathrm{z}).
 \end{split}
 \label{eq:ao-occluder-domain}
\end{equation}
Here $\omega_{\mathrm{x}\to\mathrm{z}}$ is the unit direction from $\mathrm{x}$ to $\mathrm{z}$, $\mu$ is surface area measure, and $\mathbb{I}$ denotes an indicator function. The geometric factor relating surface area to solid angle is
\begin{equation}
 J_{\Omega\!\to\!\mathcal{S}}(\mathrm{x},\mathrm{z})
 =\frac{\cosangle{\mathbf{n}_{\mathrm{z}}}{\omega_{\mathrm{z}\to\mathrm{x}}}}
 {\|\mathrm{x}-\mathrm{z}\|^2},
 \label{eq:ao-jacobian}
\end{equation}
where $\mathbf{n}_{\mathrm{z}}$ is the surface normal at the occluder.

Cosine-weighted rays from source points $\mathrm{x}_j$ generate candidates $\mathrm{z}_j$ and induce sampling densities on $\mathcal{S}$. Each receiver $\mathrm{x}_i$ re-evaluates the shared candidates for its own geometry and support, then combines their contributions using balance-heuristic MIS~\cite{MIS95} over the source distributions. Thus, receivers sharing the same candidates can obtain different AO estimates.

We use their practical biased variant, which assumes local first-hit consistency and omits additional cross-pixel validation rays while retaining the geometric terms and support tests. With one primary AO ray per valid pixel, a group of $m$ pixels provides up to $m$ candidates for each receiver, as illustrated for $m=3$ in \figref{fig:reuse-correlation}(a). For the full derivation and implementation details, see Jin et al.~\cite{OccReuse26}.

\subsection{Spatiotemporal Blue Noise}
\label{sec:stbn}
\begin{figure}[!htbp]
\centering
\includegraphics[width=\linewidth]{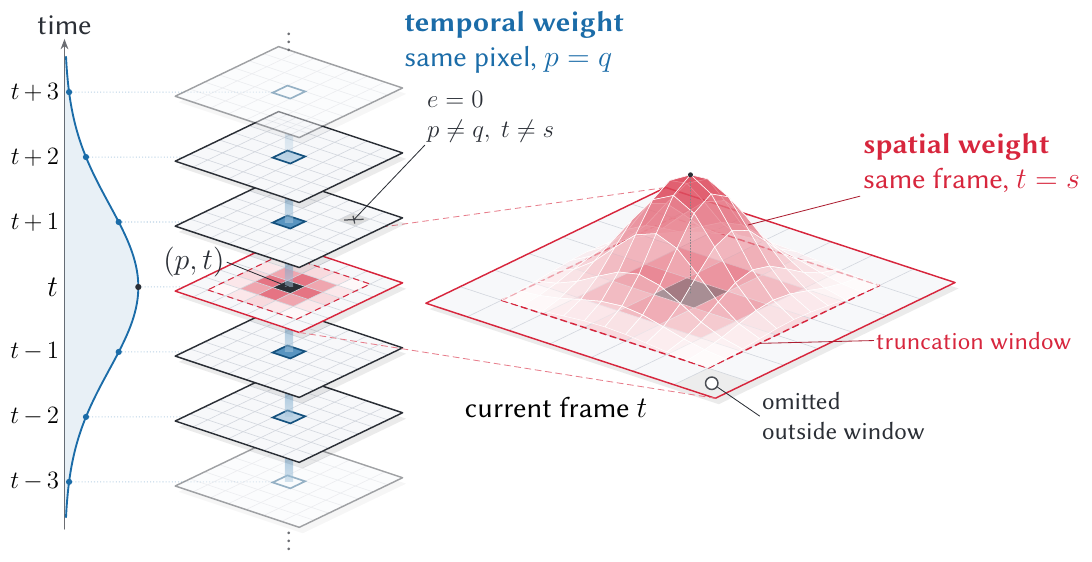}
\caption[Spatial and temporal energy neighborhoods.]{\textbf{Spatial and temporal energy neighborhoods.} Around $(p,t)$, the \textcolor[HTML]{D7263D}{red surface} shows spatial weights within frame $t$, and the \textcolor[HTML]{1B6CA8}{blue curve} shows temporal weights at pixel $p$. The pairwise energy multiplies these Gaussian positional weights by a similarity term. A cross ($\times$) marks zero interaction when both position and frame differ; an open circle ($\circ$) marks an interaction omitted outside the dashed spatial truncation window.}
\label{fig:energy-neighborhood}
\end{figure}

\begin{figure*}[!t]
\centering
\includegraphics[width=0.9\textwidth]{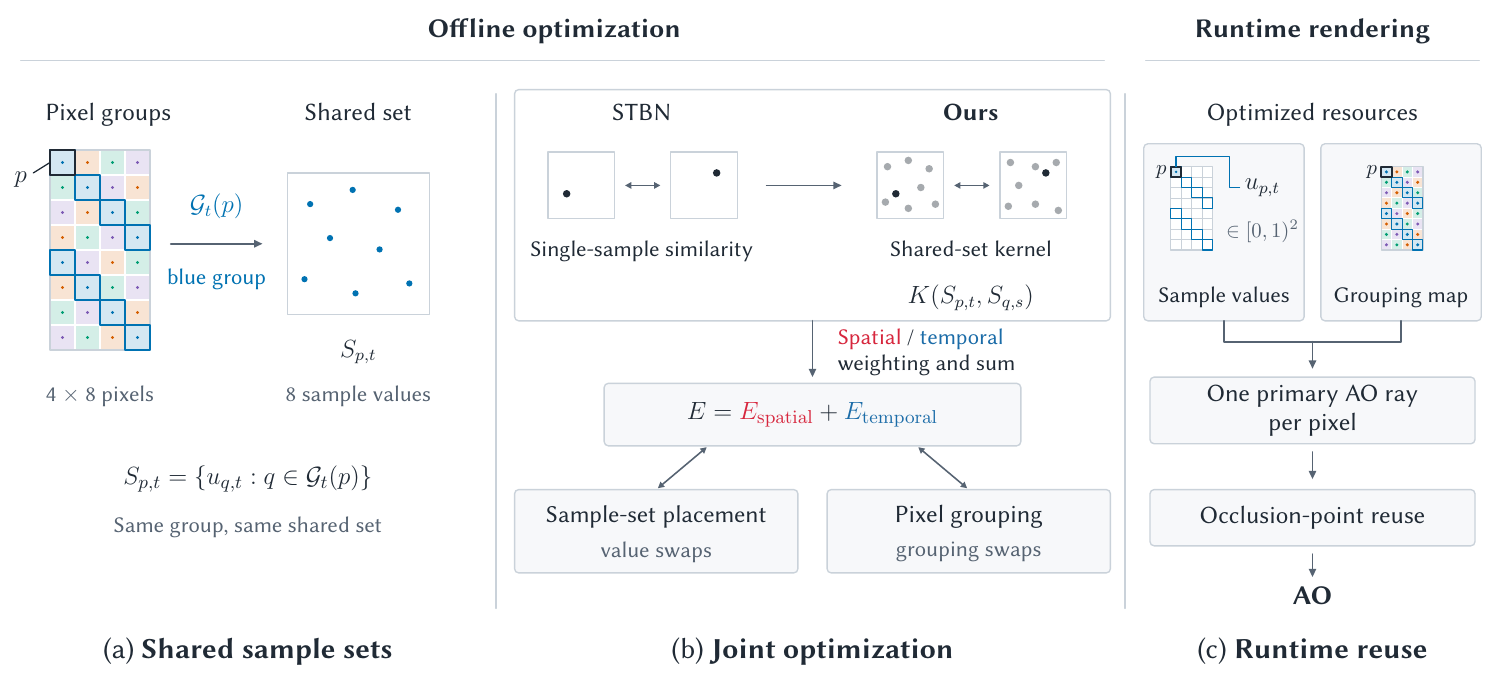}
\caption[Joint sampling and grouping design.]{\textbf{Joint sampling and grouping design.} (a) A $4\times8$ block contains four groups of eight pixels. Samples stored by the \textcolor[HTML]{0072B2}{blue group} $\mathcal G_t(p)$ form the shared set $S_{p,t}$. (b) The shared-set kernel replaces STBN's single-sample similarity. Dark dots denote each pixel's own sample; \textcolor[HTML]{A6AAAE}{gray dots} denote samples shared by the other group members. Summing \textcolor[HTML]{D7263D}{spatial} and \textcolor[HTML]{1B6CA8}{temporal} interactions gives the objective guiding value swaps and grouping swaps. (c) At runtime, each pixel traces one primary AO ray using its stored sample $u_{p,t}$ and shares occluders according to the grouping map. \textcolor[HTML]{0072B2}{Blue outlines} mark the same group in both optimized resources.}
\label{fig:method-overview}
\end{figure*}

The reuse method above uses STBN masks to generate its primary AO samples~\cite{OccReuse26}. Wolfe et al.~\cite{STBN22} construct these masks with blue-noise structure within each frame and along each pixel's temporal sequence. In their vector-valued construction, let $u_{p,t}\in\mathbb R^d$ denote the sample stored at pixel $p$ in frame $t$. Rewriting their pairwise energy in our notation gives
\begin{equation}
 \begin{aligned}
 &e_{\mathrm{STBN}}(p,t;q,s)=
 \exp\!\left(-\frac{\|u_{p,t}-u_{q,s}\|_2^{d/3}}{\sigma_S^2}\right)\\
 &\quad\cdot
 \begin{cases}
 \exp\!\left(-\dfrac{\|(p,t)-(q,s)\|_2^2}{\sigma_I^2}\right),
 & t=s\ \text{or}\ p=q,\\
 0, & \text{otherwise}.
 \end{cases}
 \end{aligned}
 \label{eq:stbn-energy}
\end{equation}
Here $d$ is the sample dimension, and $\sigma_I$ and $\sigma_S$ set the positional and sample-value scales.

Space-time distances are measured periodically. Only locations in the same frame ($t=s$) or at the same spatial position ($p=q$) interact, as illustrated in \figref{fig:energy-neighborhood}. The positional Gaussian weights nearby locations, while the sample-value term gives stronger interactions to similar values. Minimizing the summed energy through sample swaps separates similar values in space and time.

\subsection{Sampling Correlations under Reuse}

The STBN energy above compares individual samples, whereas an AO estimate under reuse depends on an entire shared set. Sharing candidates couples the sampling inputs of pixels in the same group. In regions with similar geometry and occlusion responses, these common inputs can produce correlated errors. Under the idealized assumption of identical receiver responses, pixels sharing a candidate set have identical sampling errors. Compact groups then concentrate these errors into block-like patterns, as illustrated by the $4\times2$ groups in \figref{fig:reuse-correlation}(b).

Consequently, blue-noise input samples do not by themselves ensure blue-noise error after sharing and reweighting. In \figref{fig:reuse-correlation}(c), fixed-group reuse reduces pixel-scale fluctuations but introduces coherent blocks. Denoisers may mistake these coherent patterns for genuine shading variations, allowing them to persist in the reconstructed image~\cite{ConditionalRIS23,STFReuse25}.

These observations motivate a sampling design that accounts for both shared-set similarity and the arrangement of pixels that share each set. The goal is to shape spatial and temporal error while retaining the reuse estimator and primary-ray budget.

\section{Method}
\label{sec:method}

\subsection{Overview}
\label{sec:representation}

We jointly optimize sample-set placement and pixel grouping to control the spatial and temporal distribution of complete shared sample sets (\figref{fig:method-overview}). Our energy compares these sets in the AO sampling domain and penalizes their similarity at nearby pixels and times. We minimize this energy offline through alternating value and grouping swaps, then use the resulting sampling and grouping fields to drive occlusion-point reuse during rendering.

\begin{figure}[!htbp]
\centering
\includegraphics[width=\linewidth]{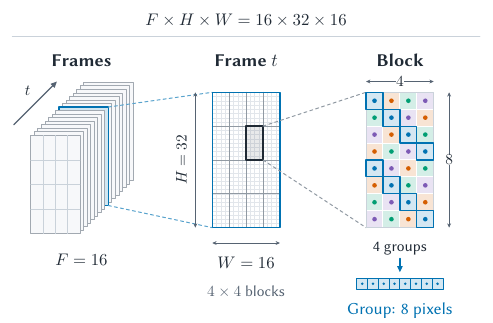}
\caption[Frame, block, and group hierarchy.]{\textbf{Frame, block, and group hierarchy.} The illustrative resource has size $F\times H\times W=16\times32\times16$. Each frame is divided into $4\times8$ pixel blocks, each containing four groups of eight pixels. Colors identify group membership; the \textcolor[HTML]{0072B2}{blue group's} members are listed below.}
\label{fig:resource-hierarchy}
\end{figure}

We construct a periodic $F\times H\times W$ resource (frames, height, width), with $N=FHW$ sample locations. Each frame is a spatial grid $\mathcal P$, divided into $4\times8$ pixel blocks (width $\times$ height), each containing four groups of $m=8$ pixels (\figref{fig:resource-hierarchy}). Let $u_{p,t}\in[0,1)^2$ be the sample value at pixel $p$ in frame $t$, and let $\mathcal G_t(p)$ denote the group containing $p$. Its shared sample set is
\begin{equation}
 S_{p,t}=\{u_{q,t}:q\in\mathcal G_t(p)\}.
 \label{eq:set}
\end{equation}
Pixels in the same group share this unordered set of parameters (\figref{fig:method-overview}(a)). The corresponding occlusion points are generated during rendering, allowing the optimized sampling and grouping to be reused across scenes.

\subsection{Reuse-Aware Spatiotemporal Energy}
\label{sec:energy}
\begin{figure*}[!b]
\centering
\includegraphics[width=0.9\textwidth]{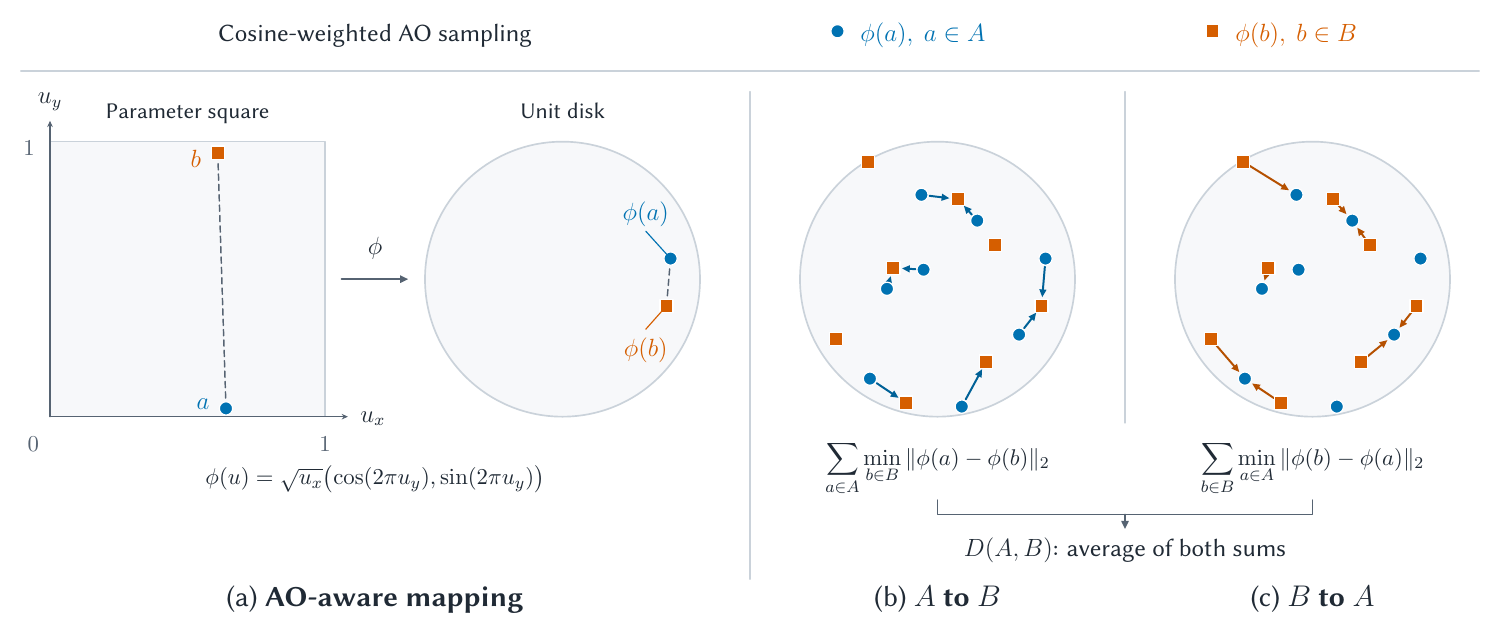}
\caption[AO-aware set dissimilarity.]{\textbf{AO-aware set dissimilarity.} (a) The illustrated samples lie near opposite angular boundaries of the parameter square but map to nearby points on the unit disk under $\phi$. (b,c) Independent nearest-neighbor searches from $A$ to $B$ and from $B$ to $A$, respectively. \textcolor[HTML]{0072B2}{Blue circles} and \textcolor[HTML]{D55E00}{orange squares} denote the eight mapped samples of each set. Arrows may converge on the same target; no one-to-one matching is imposed. Averaging the two distance sums gives $D(A,B)$ in \eqref{eq:symmetric}.}
\label{fig:ao-set-dissimilarity}
\end{figure*}

We retain the spatial and temporal neighborhoods of STBN in \eqref{eq:stbn-energy}, but replace its single-sample similarity term with a kernel over complete shared sets (\figref{fig:method-overview}(b)). Let $D(A,B)$ measure the dissimilarity of two sets in the AO sampling domain, as defined in \secref{sec:distance}. Their interaction kernel is
\begin{equation}
 K(A,B)=\exp\!\left(-\frac{D(A,B)}{\sigma_S^2}\right).
 \label{eq:kernel}
\end{equation}
Similar sets interact strongly, with $K=1$ for identical sets; $\sigma_S$ controls how this interaction decays as the sets differ.

This formulation makes pixel grouping part of the optimization. Pixels in the same group always have $K=1$, so changing their sample values alone cannot reduce this interaction. Grouping determines which pixels share a set, while sample-set placement determines which sets interact across groups. We optimize both jointly, as described in \secref{sec:search}.

We weight these set interactions by spatial or temporal proximity. For two distinct space-time locations $(p,t)$ and $(q,s)$, we define
\begin{equation}
 \begin{aligned}
 e(p,t;q,s)={}&K(S_{p,t},S_{q,s})\\
 &\quad\cdot
 \begin{cases}
  w_s(q-p), & t=s,\\
  w_t(s-t), & p=q,\\
  0, & \text{otherwise}.
 \end{cases}
 \end{aligned}
 \label{eq:pair-energy}
\end{equation}
Here the spatial and temporal weights are
\[
 w_s(\delta)=\exp\!\left(-\frac{\|\delta\|_2^2}{\sigma_I^2}\right),
 \qquad
 w_t(\tau)=\exp\!\left(-\frac{\tau^2}{\sigma_T^2}\right).
\]
We use periodic spatial and temporal displacements and truncate the weights to finite neighborhoods. \figref{fig:energy-neighborhood} illustrates these weights, with a dashed window marking spatial truncation.

To discourage similar shared sets at nearby pixels and times, we minimize
\begin{equation}
 E=E_{\mathrm{spatial}}+E_{\mathrm{temporal}},
 \label{eq:objective}
\end{equation}
where
\begin{align}
 E_{\mathrm{spatial}}
 &=\sum_{t=0}^{F-1}\sum_{p\in\mathcal P}
   \sum_{\substack{q\in\mathcal P\\q\ne p}} e(p,t;q,t),
 \label{eq:spatial}\\
 E_{\mathrm{temporal}}
 &=\sum_{p\in\mathcal P}\sum_{t=0}^{F-1}
   \sum_{\substack{s=0\\s\ne t}}^{F-1} e(p,t;p,s).
 \label{eq:temporal}
\end{align}
The spatial term discourages similar shared inputs from clustering within a frame, while the temporal term discourages their repetition at the same pixel over nearby frames. The latter shapes the sampling sequence; occlusion-point sharing itself remains spatial.

\subsection{AO-Aware Set Dissimilarity}
\label{sec:distance}
\begin{figure*}[!tbp]
\centering
\includegraphics[width=0.9\textwidth]{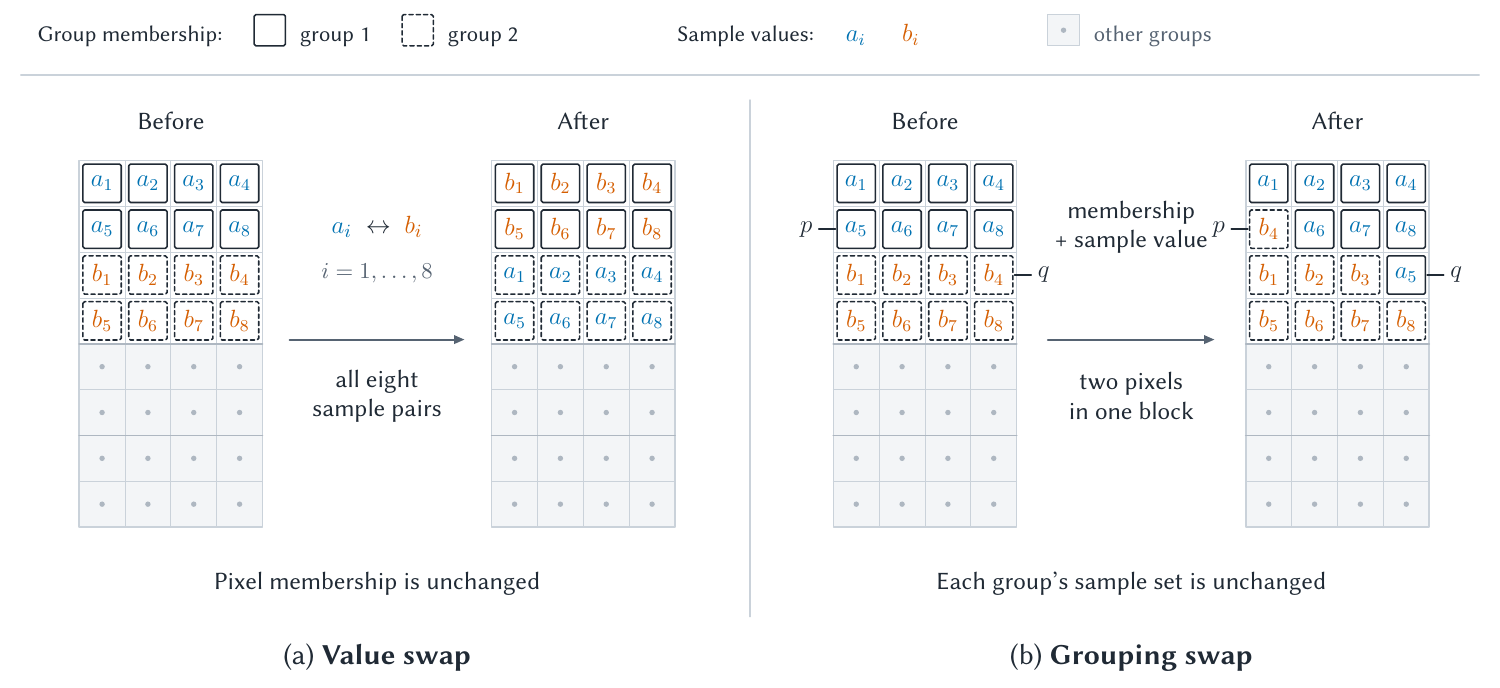}
\caption[Value swaps and grouping swaps.]{\textbf{Value swaps and grouping swaps} for $m=8$. Cells represent fixed pixel positions. Solid and dashed outlines distinguish the two selected groups; \textcolor[HTML]{0072B2}{$a_i$} and \textcolor[HTML]{D55E00}{$b_i$} denote sample values. Gray groups remain unchanged. (a) A value swap exchanges all eight corresponding sample pairs while retaining group membership. (b) A grouping swap exchanges the memberships and sample values at $p$ and $q$, preserving each group's sample set and size. The panels show independent trial swaps within one frame, using compact groups for clarity.}
\label{fig:joint-optimization}
\end{figure*}

We aim to promote blue-noise error after AO evaluation. The set dissimilarity $D$ in \eqref{eq:kernel} should therefore reflect how sample parameters map to AO ray directions. Euclidean distance in the parameter square ignores the angular periodicity and nonlinear radial mapping of cosine-weighted sampling. For example, samples near opposite angular boundaries can generate nearby directions (\figref{fig:ao-set-dissimilarity}(a)). We account for this sampling geometry by mapping each sample to the disk projection of its hemisphere direction:
\begin{equation}
 \phi(u)=\sqrt{u_x}\bigl(\cos(2\pi u_y),\sin(2\pi u_y)\bigr).
 \label{eq:disk}
\end{equation}

Under reuse, the sampling input is an unordered set: its coverage matters, rather than the ordering of its samples. For nearby receivers with similar geometry, sets covering similar directions can produce similar occlusion responses. We therefore compare two sets $A$ and $B$ of size $m$ through nearest-neighbor distances on the disk:
\begin{equation}
 \begin{split}
 D(A,B)=\tfrac12\Bigl[&\sum_{a\in A}\min_{b\in B}\|\phi(a)-\phi(b)\|_2\\
 &+\sum_{b\in B}\min_{a\in A}\|\phi(b)-\phi(a)\|_2\Bigr].
 \end{split}
 \label{eq:symmetric}
\end{equation}
The two sums independently compare each sample with its nearest counterpart in the other set (\figref{fig:ao-set-dissimilarity}(b,c)). Averaging them gives a symmetric dissimilarity that accounts for samples poorly represented in either direction, without imposing a one-to-one correspondence.

\subsection{Joint Sampling and Grouping Optimization}
\label{sec:search}

\begin{algorithm}[!htbp]
\hypersetup{linkcolor=teal!70!black}
\caption{Joint sampling and grouping}
\label{alg:joint-optimization}
\KwIn{Sample values and pixel groups; proposal budget $Q$; acceptance schedule $a_i$}
\For{$i=1\to Q$}{
 \eIf{$i\bmod 2=0$}{
  \tcp{\hyperref[par:value-swap]{Sec.~\ref*{sec:search}: Value swap}}
  Propose a value swap within one frame\;
 }{
  \tcp{\hyperref[par:grouping-swap]{Sec.~\ref*{sec:search}: Grouping swap}}
  Propose a grouping swap within one block\;
 }
 \tcp{\hyperref[par:energy-difference]{Sec.~\ref*{sec:search}: Affected interactions}}
 Compute $\Delta E=E_{\mathrm{trial}}-E_{\mathrm{current}}$\;
 \tcp{Acceptance schedule (\appref{app:method-details})}
 Draw $\xi\sim\mathcal U[0,1)$\;
 \eIf{$\Delta E<0$ \textbf{or} $\xi<a_i$}{Accept the trial swap\;}{Undo the trial swap\;}
}
\end{algorithm}

We optimize \eqref{eq:objective} by alternating value swaps and grouping swaps (\algref{alg:joint-optimization}). Each $4\times8$ block maps to a 32-lane GPU wave, keeping reuse within the block. The optimization starts from a random partition of each block into four groups, each assigned a randomly shifted eight-point sample template. Initialization and optimization parameters are detailed in \appref{app:method-details}.

\phantomsection\label{par:value-swap}
\textbf{Value swap.} We select two groups in the same frame, possibly in different blocks, and exchange their sample values at all corresponding within-group positions. This changes the shared set available to each group while preserving its pixel membership (\figref{fig:joint-optimization}(a)).

\phantomsection\label{par:grouping-swap}
\textbf{Grouping swap.} We select two pixels from different groups within one block and exchange their group memberships together with their associated sample values. This changes where the shared sets are used while preserving each group's sample set and size (\figref{fig:joint-optimization}(b)).

\phantomsection\label{par:energy-difference}
For each proposal, we compute the energy difference $\Delta E$ from interactions involving pixels whose shared set changes. These are all pixels in the two selected groups for a value swap, and only the two exchanged pixels for a grouping swap. All remaining spatial and temporal interactions cancel between the current and trial configurations.

We accept energy-decreasing proposals and allow other changes with a probability $a_i$ that decays during optimization, balancing early exploration with later refinement. The fixed-group variant retains compact $4\times2$ groups and uses value swaps alone.

\subsection{Implementation and Runtime Integration}
\label{sec:implementation}

After each accepted swap, we update the total energy by $\Delta E$. We periodically recompute the full energy to limit accumulated numerical drift.

\textbf{Baseline implementation.} Our generator runs on a single CPU thread. Spatial and temporal weights depend only on displacement and fixed kernel scales, so we precompute their exponentials. Nearest-neighbor searches compare squared distances and take square roots only after selecting the minima, since the square root preserves distance ordering.

\textbf{Mapped-coordinate caching.} We cache the disk coordinates $\phi(u)$ in \eqref{eq:disk} for every sample. Both swap operators only reassign existing values, so the cached coordinates remain valid throughout optimization. Reusing them in \eqref{eq:symmetric} avoids repeated trigonometric and square-root evaluations.

\textbf{Group-pair caching.} When computing $\Delta E$ for a value swap, different pixel interactions can involve the same pair of shared sets. Since the kernel depends only on those sets, we cache it once per target group within each source-group evaluation and apply the pixel-dependent spatial and temporal weights separately.

\textbf{SIMD evaluation.} Nearest-neighbor searches for different source samples are independent. For uncached set pairs, we evaluate these searches in parallel with SIMD, then accumulate their distances in sample order.

At runtime, we load the optimized sample and grouping fields (\figref{fig:method-overview}(c)) and assign pixels to wave lanes according to the grouping. Each valid pixel uses its assigned sample to trace one primary AO ray and shares the resulting occluder with its group. The existing reuse estimator combines these candidates. The sample and grouping fields tile periodically in space and time; rendering requires no energy evaluation. Generation time, GPU cost, and storage are reported in \secref{sec:performance}.

\FloatBarrier
\section{Experiments}
\label{sec:experiments}

We evaluate how joint sampling and grouping affect AO appearance, denoising, and quality under camera motion. Ablations and residual spectra relate these effects to sample design and grouping. We also measure runtime and storage costs and test transfer to ray-traced shadows.

\subsection{Experimental Setup}
\label{sec:setup}

We implement all variants in Falcor 8.0~\cite{Falcor} with the Vulkan backend, using inline ray queries for reuse in compute shaders. Experiments run on an Intel Core i7-12700F CPU and an NVIDIA RTX 3080 GPU at $1920\times1080$. The maximum AO ray distance is 0.1 world-space units. References use 100,000 spp white-noise sampling with double-precision accumulation.

Our primary evaluation uses 1 spp across 54 views of 8 scenes, with the same views and references for all methods. Scene coverage and additional evaluation details are given in \appref{app:experimental-details}.

We compare five configurations to examine reuse, sample design, and grouping (\tabref{tab:method-configurations}). Our primary baseline (M1) follows Jin et al.~\cite{OccReuse26}, combining STBN with fixed $4\times2$ reuse groups. The no-reuse control (M0) and random-group variant (M2) use the same STBN resource. Our optimized variants (M3 and M4) start from identical sample values, distinct from STBN. Fixed-group optimization (M3) changes sample-set placement while retaining M1's partition. Joint optimization (M4) also changes group membership, starting from the random partition used by M2.
\begin{table}[!htbp]
\centering
\small
\caption{\textbf{Sampling and grouping configurations.} M0 uses no reuse; M1--M4 share occlusion points within groups of eight.}
\label{tab:method-configurations}
\setlength{\tabcolsep}{6pt}
\renewcommand{\arraystretch}{1.15}
\begin{tabular}{@{}ccc@{}}
\toprule
Method & Sampling & Grouping \\
\midrule
M0 & STBN & No reuse \\
M1~\cite{OccReuse26} & STBN & Fixed $4\times2$ \\
M2 & STBN & Random \\
M3 & Optimized & Fixed $4\times2$ \\
\textbf{M4 (Ours)} & Optimized & Optimized \\
\bottomrule
\end{tabular}
\end{table}

All reuse variants use the same biased estimator with groups of 8 confined to $4\times8$ blocks. M1 and M2 use screen-addressed STBN. M3 and M4 use $F\times H\times W=64\times128\times128$ resources optimized with $\sigma_I=1.0$, $\sigma_T=1.9$, and $\sigma_S=2.1$.

We report MSE on linear results clamped to $[0,1]$ and FLIP-LDR~\cite{FLIP20} on the corresponding sRGB images at 67 pixels per degree. Metrics cover the full image unless a crop is specified. Denoising uses OptiX 9.0 with the same configuration for all methods and clamped color inputs only.

The scene tables report per-view error ratios to M0 under the same metric and denoising state, averaged within each scene. The Average row weights the 8 scenes equally.

\begin{figure*}[p]
\centering
\input{section/5/fig-cvm-1spp-native-three-views}
\par\vspace{10pt}
\input{section/5/fig-cvm-1spp-denoised-three-views}
\end{figure*}

\begin{table*}[!tbp]
\centering
\caption{\textbf{AO error ratios at 1 spp, before and after denoising.} Each entry averages per-view error ratios to M0 within a scene; Average weights scenes equally. \captionkey{rankFirst}{Lowest} and \captionkey{rankSecond}{second-lowest} ratios are highlighted among M1--M4 for each metric and denoising state.}
\label{tab:cvm-1spp-scene-table}
\begingroup
\setlength{\tabcolsep}{1.3pt}
\setlength{\fboxsep}{1pt}
\renewcommand{\arraystretch}{1.1}
\fontsize{8}{9.5}\selectfont
\begin{adjustbox}{max width=\linewidth,center}
\begin{tabular}{@{}l*{8}{c}@{\hspace{8pt}}*{8}{c}@{}}
\toprule
 & \multicolumn{8}{c}{Before denoising} & \multicolumn{8}{c}{After denoising} \\
\cmidrule(lr){2-9}\cmidrule(l){10-17}
\multicolumn{1}{c}{Scene} & \multicolumn{4}{c}{MSE $\downarrow$} & \multicolumn{4}{c}{FLIP $\downarrow$} & \multicolumn{4}{c}{MSE $\downarrow$} & \multicolumn{4}{c}{FLIP $\downarrow$} \\
\cmidrule(lr){2-5}\cmidrule(lr){6-9}\cmidrule(lr){10-13}\cmidrule(lr){14-17}
 & M1 & M2 & M3 & M4 & M1 & M2 & M3 & M4 & M1 & M2 & M3 & M4 & M1 & M2 & M3 & M4 \\
\midrule
CartoonRoom & \colorbox[RGB]{255,204,153}{\strut 0.15x} & \colorbox{white}{\strut 0.21x} & \colorbox[RGB]{255,153,153}{\strut 0.12x} & \colorbox{white}{\strut 0.17x} & \colorbox{white}{\strut 0.86x} & \colorbox{white}{\strut 0.77x} & \colorbox[RGB]{255,204,153}{\strut 0.76x} & \colorbox[RGB]{255,153,153}{\strut 0.65x} & \colorbox{white}{\strut 7.88x} & \colorbox[RGB]{255,204,153}{\strut 1.30x} & \colorbox{white}{\strut 5.86x} & \colorbox[RGB]{255,153,153}{\strut 0.83x} & \colorbox{white}{\strut 1.84x} & \colorbox[RGB]{255,204,153}{\strut 1.21x} & \colorbox{white}{\strut 1.62x} & \colorbox[RGB]{255,153,153}{\strut 0.95x} \\[2pt]
FirePlaceRoom & \colorbox[RGB]{255,204,153}{\strut 0.17x} & \colorbox{white}{\strut 0.24x} & \colorbox[RGB]{255,153,153}{\strut 0.14x} & \colorbox{white}{\strut 0.20x} & \colorbox{white}{\strut 0.86x} & \colorbox{white}{\strut 0.77x} & \colorbox[RGB]{255,204,153}{\strut 0.75x} & \colorbox[RGB]{255,153,153}{\strut 0.66x} & \colorbox{white}{\strut 7.18x} & \colorbox[RGB]{255,204,153}{\strut 1.09x} & \colorbox{white}{\strut 5.18x} & \colorbox[RGB]{255,153,153}{\strut 0.76x} & \colorbox{white}{\strut 1.79x} & \colorbox[RGB]{255,204,153}{\strut 1.11x} & \colorbox{white}{\strut 1.54x} & \colorbox[RGB]{255,153,153}{\strut 0.89x} \\[2pt]
BistroInterior & \colorbox[RGB]{255,204,153}{\strut 0.20x} & \colorbox{white}{\strut 0.27x} & \colorbox[RGB]{255,153,153}{\strut 0.17x} & \colorbox{white}{\strut 0.24x} & \colorbox{white}{\strut 0.88x} & \colorbox{white}{\strut 0.79x} & \colorbox[RGB]{255,204,153}{\strut 0.78x} & \colorbox[RGB]{255,153,153}{\strut 0.69x} & \colorbox{white}{\strut 6.17x} & \colorbox[RGB]{255,204,153}{\strut 1.09x} & \colorbox{white}{\strut 4.62x} & \colorbox[RGB]{255,153,153}{\strut 0.79x} & \colorbox{white}{\strut 1.68x} & \colorbox[RGB]{255,204,153}{\strut 1.10x} & \colorbox{white}{\strut 1.47x} & \colorbox[RGB]{255,153,153}{\strut 0.91x} \\[2pt]
BistroExterior & \colorbox[RGB]{255,204,153}{\strut 0.25x} & \colorbox{white}{\strut 0.35x} & \colorbox[RGB]{255,153,153}{\strut 0.23x} & \colorbox{white}{\strut 0.33x} & \colorbox{white}{\strut 0.89x} & \colorbox{white}{\strut 0.83x} & \colorbox[RGB]{255,204,153}{\strut 0.83x} & \colorbox[RGB]{255,153,153}{\strut 0.77x} & \colorbox{white}{\strut 5.17x} & \colorbox[RGB]{255,204,153}{\strut 1.08x} & \colorbox{white}{\strut 4.22x} & \colorbox[RGB]{255,153,153}{\strut 0.82x} & \colorbox{white}{\strut 1.46x} & \colorbox[RGB]{255,204,153}{\strut 1.02x} & \colorbox{white}{\strut 1.34x} & \colorbox[RGB]{255,153,153}{\strut 0.88x} \\[2pt]
Sibenik & \colorbox[RGB]{255,204,153}{\strut 0.19x} & \colorbox{white}{\strut 0.27x} & \colorbox[RGB]{255,153,153}{\strut 0.16x} & \colorbox{white}{\strut 0.24x} & \colorbox{white}{\strut 0.88x} & \colorbox[RGB]{255,204,153}{\strut 0.79x} & \colorbox{white}{\strut 0.79x} & \colorbox[RGB]{255,153,153}{\strut 0.70x} & \colorbox{white}{\strut 6.97x} & \colorbox[RGB]{255,204,153}{\strut 1.02x} & \colorbox{white}{\strut 5.20x} & \colorbox[RGB]{255,153,153}{\strut 0.71x} & \colorbox{white}{\strut 1.54x} & \colorbox[RGB]{255,204,153}{\strut 1.00x} & \colorbox{white}{\strut 1.37x} & \colorbox[RGB]{255,153,153}{\strut 0.82x} \\[2pt]
Sponza & \colorbox[RGB]{255,204,153}{\strut 0.21x} & \colorbox{white}{\strut 0.28x} & \colorbox[RGB]{255,153,153}{\strut 0.18x} & \colorbox{white}{\strut 0.25x} & \colorbox{white}{\strut 0.88x} & \colorbox{white}{\strut 0.80x} & \colorbox[RGB]{255,204,153}{\strut 0.79x} & \colorbox[RGB]{255,153,153}{\strut 0.71x} & \colorbox{white}{\strut 12.80x} & \colorbox[RGB]{255,204,153}{\strut 1.32x} & \colorbox{white}{\strut 8.52x} & \colorbox[RGB]{255,153,153}{\strut 0.79x} & \colorbox{white}{\strut 2.05x} & \colorbox[RGB]{255,204,153}{\strut 1.18x} & \colorbox{white}{\strut 1.78x} & \colorbox[RGB]{255,153,153}{\strut 0.92x} \\[2pt]
Kitchen & \colorbox{white}{\strut 0.12x} & \colorbox{white}{\strut 0.16x} & \colorbox[RGB]{255,153,153}{\strut 0.08x} & \colorbox[RGB]{255,204,153}{\strut 0.11x} & \colorbox{white}{\strut 0.86x} & \colorbox{white}{\strut 0.73x} & \colorbox[RGB]{255,204,153}{\strut 0.71x} & \colorbox[RGB]{255,153,153}{\strut 0.55x} & \colorbox{white}{\strut 17.79x} & \colorbox[RGB]{255,204,153}{\strut 1.99x} & \colorbox{white}{\strut 11.32x} & \colorbox[RGB]{255,153,153}{\strut 0.82x} & \colorbox{white}{\strut 2.75x} & \colorbox[RGB]{255,204,153}{\strut 1.58x} & \colorbox{white}{\strut 2.26x} & \colorbox[RGB]{255,153,153}{\strut 0.97x} \\[2pt]
MeasureOneF5 & \colorbox[RGB]{255,204,153}{\strut 0.17x} & \colorbox{white}{\strut 0.23x} & \colorbox[RGB]{255,153,153}{\strut 0.15x} & \colorbox{white}{\strut 0.20x} & \colorbox{white}{\strut 0.87x} & \colorbox[RGB]{255,204,153}{\strut 0.77x} & \colorbox{white}{\strut 0.81x} & \colorbox[RGB]{255,153,153}{\strut 0.67x} & \colorbox{white}{\strut 7.68x} & \colorbox[RGB]{255,204,153}{\strut 1.15x} & \colorbox{white}{\strut 6.34x} & \colorbox[RGB]{255,153,153}{\strut 0.79x} & \colorbox{white}{\strut 2.02x} & \colorbox[RGB]{255,204,153}{\strut 1.19x} & \colorbox{white}{\strut 1.86x} & \colorbox[RGB]{255,153,153}{\strut 0.92x} \\[2pt]
\midrule
\textbf{Average} & \colorbox[RGB]{255,204,153}{\strut 0.18x} & \colorbox{white}{\strut 0.25x} & \colorbox[RGB]{255,153,153}{\strut 0.15x} & \colorbox{white}{\strut 0.22x} & \colorbox{white}{\strut 0.87x} & \colorbox{white}{\strut 0.78x} & \colorbox[RGB]{255,204,153}{\strut 0.78x} & \colorbox[RGB]{255,153,153}{\strut 0.67x} & \colorbox{white}{\strut 8.96x} & \colorbox[RGB]{255,204,153}{\strut 1.25x} & \colorbox{white}{\strut 6.41x} & \colorbox[RGB]{255,153,153}{\strut 0.79x} & \colorbox{white}{\strut 1.89x} & \colorbox[RGB]{255,204,153}{\strut 1.18x} & \colorbox{white}{\strut 1.65x} & \colorbox[RGB]{255,153,153}{\strut 0.91x} \\[2pt]
\bottomrule
\end{tabular}
\end{adjustbox}
\endgroup
\end{table*}

\Needspace{13\baselineskip}
\subsection{AO Quality at 1 spp}
\label{sec:direct-comparison}

At 1 spp, joint optimization (M4) replaces the regular block patterns of fixed-group STBN reuse (M1) with finer, less conspicuous noise (\figref{fig:cvm-1spp-native-three-views}). The improvement is most apparent in smooth shading and contact regions, where the baseline's coherent fluctuations remain visible. Among M0--M4, the joint method achieves the lowest mean FLIP ratio in all 8 scenes (\tabref{tab:cvm-1spp-scene-table}).

Its average unfiltered MSE ratio is slightly higher than that of fixed-group reuse (M1), highlighting the importance of error structure alongside error magnitude.

\begin{figure*}[!t]
\centering
\includegraphics[width=\textwidth]{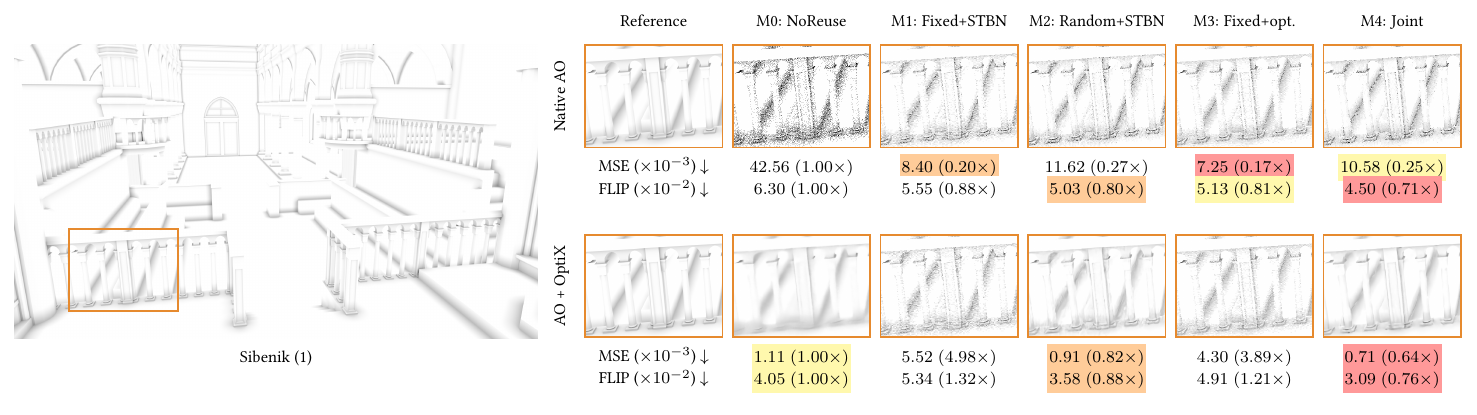}
\caption{\textbf{Denoising the same AO view in Sibenik~(1) at 1 spp.} Top: unfiltered input; bottom: color-only OptiX output. M4 starts with higher MSE than M3 but yields lower MSE and FLIP after denoising. Metrics are measured over the full image; parentheses give ratios to M0 in the same row. \captionkey{rankFirst}{Best}, \captionkey{rankSecond}{second-best}, and \captionkey{rankThird}{third-best} results are highlighted for each metric.}
\label{fig:cvm-1spp-paired-detail-sibenik-1}
\end{figure*}

\subsection{Quality after Denoising}
\label{sec:denoising}

The block-like noise of fixed-group reuse persists after denoising, leaving structured residuals (\figref{fig:cvm-1spp-denoised-three-views}). The fixed-group baseline (M1) consequently has higher mean MSE and FLIP ratios than the no-reuse control (M0). With the same denoiser, the finer noise of joint optimization (M4) yields cleaner reconstructions and the lowest mean MSE and FLIP ratios in all 8 scenes (\tabref{tab:cvm-1spp-scene-table}).

The paired Sibenik~(1) comparison illustrates the role of input noise structure (\figref{fig:cvm-1spp-paired-detail-sibenik-1}). Fixed-group sample optimization (M3) has lower input MSE than joint optimization (M4), yet the latter yields lower MSE and FLIP after denoising. Lower input MSE alone therefore does not ensure a better reconstruction.

Comparisons at a nominal 2 ms AO budget show broadly similar trends before and after denoising (\appref{app:time-budget}).

\begin{figure*}[!tbp]
\centering
\begin{minipage}[t]{\dimexpr(\textwidth-\columnsep)/2\relax}
\input{section/5/animation/fig-cvm-anima-frame-crop-taa-off}
\end{minipage}\hfill
\begin{minipage}[t]{\dimexpr(\textwidth-\columnsep)/2\relax}
\input{section/5/animation/fig-cvm-anima-frame-crop-taa-on}
\end{minipage}
\par\vspace{6pt}
\input{section/5/animation/fig-cvm-anima-error-curves}
\end{figure*}

\Needspace{12\baselineskip}
\subsection{Quality under Camera Motion}
\label{sec:noise-temporal}

We compare joint optimization (M4) with fixed-group STBN reuse (M1) and the no-reuse control (M0) along a 300-frame Sibenik camera path at 1 spp, with and without TAA. Sampling advances continuously, with a matching reference for each frame. TAA settings are given in \appref{app:temporal-settings}.

Without TAA, joint optimization produces finer, less structured noise (\figref{fig:cvm-anima-frame-crop-taa-off}). Its mean MSE is slightly higher than that of fixed-group reuse, while its mean FLIP is lower than for either STBN configuration (\tabref{tab:cvm-anima-average-errors}).

\Needspace{5\baselineskip}
With TAA, the joint method produces cleaner accumulated results (\figref{fig:cvm-anima-frame-crop-taa-on}) and lower mean MSE and FLIP than both STBN configurations (\tabref{tab:cvm-anima-average-errors}, \figref{fig:cvm-anima-error-curves}).

The supplementary videos show the full trajectory with and without TAA. In both settings, the joint method exhibits less visible flicker and better preserves scene details than M0 and M1.
\begin{table}[!t]
\centering
\caption{\textbf{Mean AO error during camera motion.} Full-image errors are averaged over the 300-frame Sibenik trajectory at 1 spp. \captionkey{rankFirst}{Lowest} and \captionkey{rankSecond}{second-lowest} errors are highlighted within each TAA state.}
\label{tab:cvm-anima-average-errors}
\begingroup
\setlength{\tabcolsep}{2.5pt}
\setlength{\fboxsep}{1pt}
\renewcommand{\arraystretch}{1.15}
\fontsize{8}{10}\selectfont
\begin{adjustbox}{max width=\linewidth}
\begin{tabular}{@{}clccc@{}}
\toprule
TAA & Metric & M0 & M1 & M4 \\
\midrule
\multirow{2}{*}{Off} & MSE ($\times10^{-3}$) $\downarrow$ & \colorbox{white}{\strut 42.61} & \colorbox[RGB]{255,153,153}{\strut 8.02} & \colorbox[RGB]{255,204,153}{\strut 9.83} \\[2pt]
 & FLIP ($\times10^{-2}$) $\downarrow$ & \colorbox{white}{\strut 6.39} & \colorbox[RGB]{255,204,153}{\strut 5.59} & \colorbox[RGB]{255,153,153}{\strut 4.45} \\[2pt]
\midrule
\multirow{2}{*}{On} & MSE ($\times10^{-3}$) $\downarrow$ & \colorbox{white}{\strut 3.05} & \colorbox[RGB]{255,204,153}{\strut 1.19} & \colorbox[RGB]{255,153,153}{\strut 0.75} \\[2pt]
 & FLIP ($\times10^{-2}$) $\downarrow$ & \colorbox{white}{\strut 5.68} & \colorbox[RGB]{255,204,153}{\strut 3.71} & \colorbox[RGB]{255,153,153}{\strut 2.83} \\[2pt]
\bottomrule
\end{tabular}
\end{adjustbox}
\endgroup

\end{table}

\subsection{Analysis of Sampling and Grouping}
\label{sec:ablation}
\begin{table*}[!t]
\centering
\caption{\textbf{Ablation study on unfiltered AO at 1 spp.} Each entry averages per-view FLIP error ratios to M0 within a scene; Average weights scenes equally. M8 uses the identity map in the set dissimilarity. \captionkey{rankFirst}{Lowest} and \captionkey{rankSecond}{second-lowest} ratios are highlighted in each row.}
\label{tab:cvm-1spp-flip-ablation}
\begingroup
\setlength{\tabcolsep}{3pt}
\setlength{\fboxsep}{1pt}
\renewcommand{\arraystretch}{1.1}
\fontsize{8}{9.5}\selectfont
\begin{adjustbox}{max width=\linewidth,center}
\begin{tabular}{@{}l*{8}{c}@{}}
\toprule
 & \multicolumn{4}{c}{Primary comparisons} & \multicolumn{4}{c}{Additional ablations} \\
\cmidrule(lr){2-5}\cmidrule(l){6-9}
\multicolumn{1}{c}{Scene} & M1 & M2 & M3 & M4 & M5 & M6 & M7 & M8 \\
 & & & & & Init. only & Value only & Grouping only & $\phi(u)=u$ \\
\midrule
CartoonRoom & \colorbox[RGB]{255,255,255}{\strut 0.860$\times$} & \colorbox[RGB]{255,255,255}{\strut 0.771$\times$} & \colorbox[RGB]{255,255,255}{\strut 0.761$\times$} & \colorbox[RGB]{255,153,153}{\strut 0.652$\times$} & \colorbox[RGB]{255,255,255}{\strut 0.731$\times$} & \colorbox[RGB]{255,255,255}{\strut 0.676$\times$} & \colorbox[RGB]{255,255,255}{\strut 0.707$\times$} & \colorbox[RGB]{255,204,153}{\strut 0.654$\times$} \\[2pt]
FirePlaceRoom & \colorbox[RGB]{255,255,255}{\strut 0.861$\times$} & \colorbox[RGB]{255,255,255}{\strut 0.770$\times$} & \colorbox[RGB]{255,255,255}{\strut 0.749$\times$} & \colorbox[RGB]{255,153,153}{\strut 0.657$\times$} & \colorbox[RGB]{255,255,255}{\strut 0.741$\times$} & \colorbox[RGB]{255,255,255}{\strut 0.689$\times$} & \colorbox[RGB]{255,255,255}{\strut 0.709$\times$} & \colorbox[RGB]{255,204,153}{\strut 0.662$\times$} \\[2pt]
BistroInterior & \colorbox[RGB]{255,255,255}{\strut 0.883$\times$} & \colorbox[RGB]{255,255,255}{\strut 0.785$\times$} & \colorbox[RGB]{255,255,255}{\strut 0.784$\times$} & \colorbox[RGB]{255,153,153}{\strut 0.691$\times$} & \colorbox[RGB]{255,255,255}{\strut 0.779$\times$} & \colorbox[RGB]{255,255,255}{\strut 0.724$\times$} & \colorbox[RGB]{255,255,255}{\strut 0.744$\times$} & \colorbox[RGB]{255,204,153}{\strut 0.697$\times$} \\[2pt]
BistroExterior & \colorbox[RGB]{255,255,255}{\strut 0.894$\times$} & \colorbox[RGB]{255,255,255}{\strut 0.832$\times$} & \colorbox[RGB]{255,255,255}{\strut 0.831$\times$} & \colorbox[RGB]{255,153,153}{\strut 0.768$\times$} & \colorbox[RGB]{255,255,255}{\strut 0.833$\times$} & \colorbox[RGB]{255,255,255}{\strut 0.803$\times$} & \colorbox[RGB]{255,255,255}{\strut 0.811$\times$} & \colorbox[RGB]{255,204,153}{\strut 0.784$\times$} \\[2pt]
Sibenik & \colorbox[RGB]{255,255,255}{\strut 0.876$\times$} & \colorbox[RGB]{255,255,255}{\strut 0.786$\times$} & \colorbox[RGB]{255,255,255}{\strut 0.790$\times$} & \colorbox[RGB]{255,153,153}{\strut 0.696$\times$} & \colorbox[RGB]{255,255,255}{\strut 0.779$\times$} & \colorbox[RGB]{255,255,255}{\strut 0.728$\times$} & \colorbox[RGB]{255,255,255}{\strut 0.753$\times$} & \colorbox[RGB]{255,204,153}{\strut 0.701$\times$} \\[2pt]
Sponza & \colorbox[RGB]{255,255,255}{\strut 0.884$\times$} & \colorbox[RGB]{255,255,255}{\strut 0.797$\times$} & \colorbox[RGB]{255,255,255}{\strut 0.788$\times$} & \colorbox[RGB]{255,153,153}{\strut 0.707$\times$} & \colorbox[RGB]{255,255,255}{\strut 0.786$\times$} & \colorbox[RGB]{255,255,255}{\strut 0.735$\times$} & \colorbox[RGB]{255,255,255}{\strut 0.761$\times$} & \colorbox[RGB]{255,204,153}{\strut 0.708$\times$} \\[2pt]
Kitchen & \colorbox[RGB]{255,255,255}{\strut 0.856$\times$} & \colorbox[RGB]{255,255,255}{\strut 0.726$\times$} & \colorbox[RGB]{255,255,255}{\strut 0.707$\times$} & \colorbox[RGB]{255,153,153}{\strut 0.553$\times$} & \colorbox[RGB]{255,255,255}{\strut 0.665$\times$} & \colorbox[RGB]{255,255,255}{\strut 0.592$\times$} & \colorbox[RGB]{255,255,255}{\strut 0.630$\times$} & \colorbox[RGB]{255,204,153}{\strut 0.560$\times$} \\[2pt]
MeasureOneF5 & \colorbox[RGB]{255,255,255}{\strut 0.872$\times$} & \colorbox[RGB]{255,255,255}{\strut 0.774$\times$} & \colorbox[RGB]{255,255,255}{\strut 0.806$\times$} & \colorbox[RGB]{255,153,153}{\strut 0.672$\times$} & \colorbox[RGB]{255,255,255}{\strut 0.772$\times$} & \colorbox[RGB]{255,255,255}{\strut 0.708$\times$} & \colorbox[RGB]{255,255,255}{\strut 0.734$\times$} & \colorbox[RGB]{255,204,153}{\strut 0.675$\times$} \\[2pt]
\midrule
\textbf{Average} & \colorbox[RGB]{255,255,255}{\strut 0.873$\times$} & \colorbox[RGB]{255,255,255}{\strut 0.780$\times$} & \colorbox[RGB]{255,255,255}{\strut 0.777$\times$} & \colorbox[RGB]{255,153,153}{\strut 0.674$\times$} & \colorbox[RGB]{255,255,255}{\strut 0.761$\times$} & \colorbox[RGB]{255,255,255}{\strut 0.707$\times$} & \colorbox[RGB]{255,255,255}{\strut 0.731$\times$} & \colorbox[RGB]{255,204,153}{\strut 0.680$\times$} \\[2pt]
\bottomrule
\end{tabular}
\end{adjustbox}
\endgroup
\end{table*}

\begin{figure*}[!b]
\centering
\includegraphics[width=0.9\textwidth]{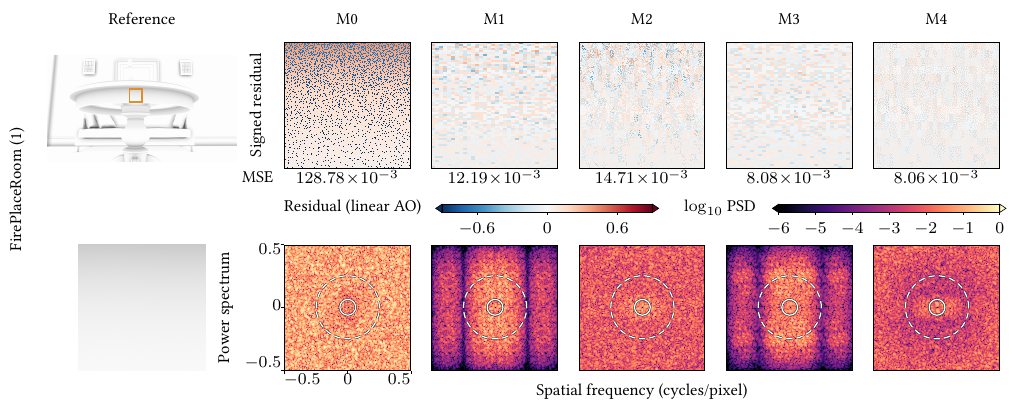}
\caption{\textbf{AO residuals and spectra in FirePlaceRoom~(1) at 1 spp.} Top: signed residuals (\textcolor{blue}{negative}, \textcolor{red}{positive}). Bottom: centered $\log_{10}$ PSD; brighter colors indicate more power, and spatial frequency increases with distance from the center. Each row uses a common color scale across methods. The solid ($r=1/16$) and dashed ($r=1/4$) circles separate low, middle, and high frequencies, in cycles/pixel. MSE is measured in the marked $128\times128$ region before mean removal or windowing.}
\label{fig:cvm-ao-spectrum-FirePlaceRoom-1-clamp-comparison}
\end{figure*}

\begingroup\widowpenalty=10000
The main comparisons already reveal distinct effects of sample design and grouping. With fixed groups, our sample design (M3) reduces MSE and FLIP relative to the STBN baseline (M1), before and after denoising, but retains structured residuals. Random grouping with STBN (M2) also improves FLIP and denoised quality over fixed-group reuse. Joint optimization (M4) improves on both variants in FLIP and denoised quality (\tabref{tab:cvm-1spp-scene-table}; visual comparisons in Figs.~\ref{fig:cvm-1spp-native-three-views}, \ref{fig:cvm-1spp-denoised-three-views}, and~\ref{fig:cvm-1spp-paired-detail-sibenik-1}). Together, these results support designing sample-set placement and pixel grouping jointly.
\par\endgroup

We further isolate the contributions of the swap operators and AO-domain distance using unfiltered FLIP at 1 spp (\tabref{tab:cvm-1spp-flip-ablation}). The full method and its ablations (M4--M8) start from identical sample values and the same initial random partition, using $64\times128\times128$ resources. Each optimized variant receives a total budget of $100N$ swap proposals. The initialization-only baseline (M5) retains this starting configuration without swaps.

\Needspace{3\baselineskip}
\textbf{Energy-guided optimization.} We first evaluate the swap operators separately. Value-only optimization (M6) exchanges complete sample sets while holding the initial grouping fixed. Grouping-only optimization (M7) exchanges pixel memberships together with their associated sample values, preserving each group's sample-set contents while allowing per-pixel values to change. Both variants lower FLIP in all 8 scenes compared with initialization alone (M5), showing that each operator contributes beyond the initial sample construction and partition.

\Needspace{4\baselineskip}
\textbf{Joint sampling and grouping.} At the same total proposal budget, joint optimization (M4) lowers FLIP relative to both value-only optimization (M6) and grouping-only optimization (M7) in every scene. The first comparison shows that optimizing membership improves an already random partition; the second establishes the additional benefit of rearranging complete sample sets. The two operators thus provide complementary improvements.

\textbf{AO-domain distance.} To isolate the effect of the AO mapping, M8 uses $\phi(u)=u$ in \eqref{eq:symmetric}, with the same joint optimization and runtime sampling as M4. The disk mapping in \eqref{eq:disk} slightly improves FLIP, supporting the use of AO sampling geometry in the set comparison.

\subsection{Residual Frequency Analysis}
\label{sec:residual-frequency}

To relate the visual differences to error structure, we examine AO residuals and their frequency content in the same $128\times128$ region of interest (ROI) on the smooth table front in FirePlaceRoom~(1). The comparison uses one unfiltered 1 spp frame per method (\figref{fig:cvm-ao-spectrum-FirePlaceRoom-1-clamp-comparison}). We compute the power spectral density (PSD) of signed linear AO residuals after mean removal and Hann windowing; \appref{app:residual-spectra} gives the full procedure.
\begin{figure}[!b]
\centering
\includegraphics[width=0.95\columnwidth]{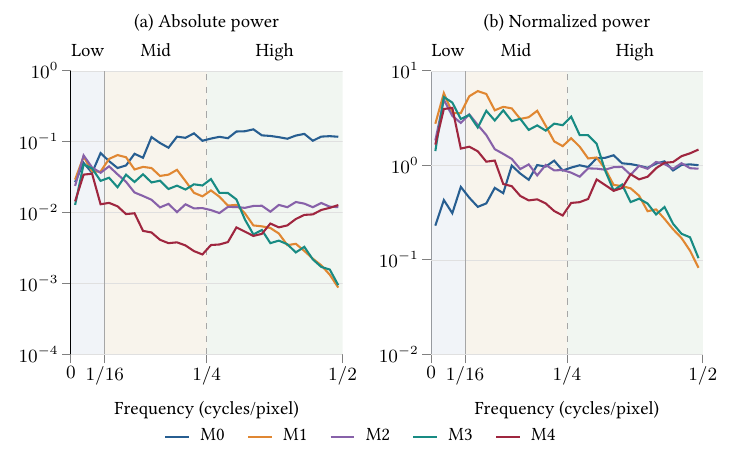}
\caption{\textbf{Radial spectra of the FirePlaceRoom~(1) residuals.} Absolute (a) and normalized (b) PSD, averaged over 32 equal-width radial bins. In (b), each spectrum is divided by its mean over the full two-dimensional frequency grid to compare relative frequency content. Both vertical axes are logarithmic; shading marks the low-, middle-, and high-frequency bands defined in \appref{app:residual-spectra}.}
\label{fig:cvm-ao-spectrum-FirePlaceRoom-1-clamp-curves}
\end{figure}

The residual maps in \figref{fig:cvm-ao-spectrum-FirePlaceRoom-1-clamp-comparison} show rectangular patches of similarly signed error for fixed-group STBN reuse (M1). Sample optimization within fixed groups (M3) reduces their magnitude but retains the pattern, while random grouping (M2) breaks the blocks into irregular fluctuations. Joint optimization (M4) produces finer, less coherent residuals. The spectra below distinguish their spatial scales: frequencies near the center describe broad variations, whereas those farther out describe finer variations. The fixed-group variants (M1 and M3) exhibit pronounced low- and middle-frequency concentrations and directional patterns, which are less apparent with joint optimization.

\figref{fig:cvm-ao-spectrum-FirePlaceRoom-1-clamp-curves} summarizes these spectra by averaging power over directions at each radial frequency. Panel (a) compares absolute power at each spatial scale. Panel (b) normalizes each spectrum by its mean over the full two-dimensional frequency grid, separating the relative distribution of power from its overall level. Both panels show lower middle-frequency power for M4 than for M3.

In this region, fixed-group sample optimization (M3) and joint optimization (M4) have nearly identical MSE but markedly different frequency distributions. Integrating the two-dimensional PSD over the low- and middle-frequency bands gives about 33\% and 80\% less power for M4, respectively, while its high-frequency power is greater. Thus, comparable pixelwise error takes different spatial forms: the fixed-group variant retains coherent patches, whereas the joint method produces finer fluctuations.

\begin{figure*}[!t]
\centering
\includegraphics[width=\textwidth]{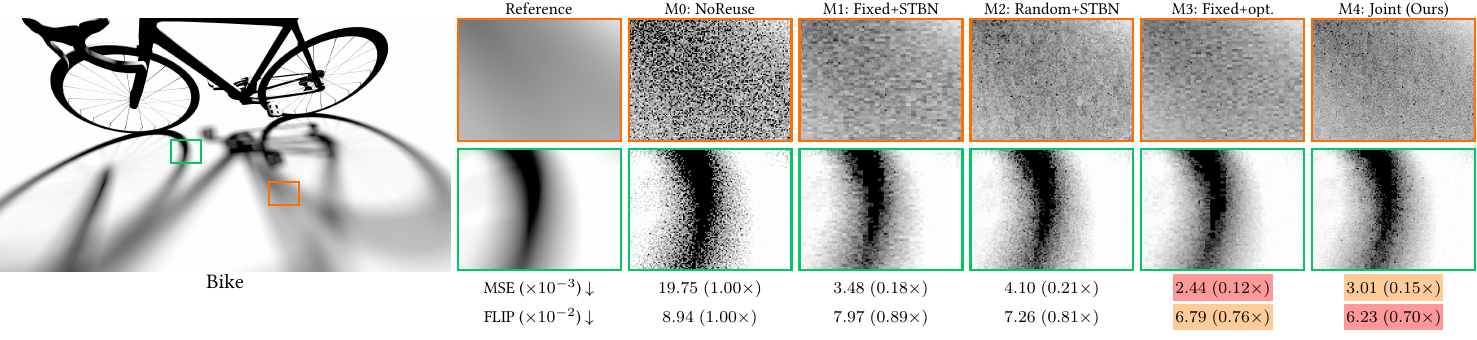}
\caption{\textbf{Unfiltered soft shadows in Bike at 4 spp.} AO-optimized resources are applied directly, without shadow-specific optimization. Outlined regions are enlarged for comparison. Annotations report full-image MSE and FLIP, with ratios to M0 in parentheses. \captionkey{rankFirst}{Lowest} and \captionkey{rankSecond}{second-lowest} errors are highlighted for each metric.}
\label{fig:cvm-shadow-bike_v1-4spp-all-methods}
\end{figure*}

\subsection{Performance and Storage}
\label{sec:performance}

At 1 spp, the joint method (M4) has an AO-pass GPU cost comparable to that of fixed-group STBN reuse (M1) across the 8 scenes (\tabref{tab:cvm-gpu-time}).
\begin{table}[!htbp]
\centering
\caption{\textbf{AO-pass GPU time at 1 spp.} Each view is timed over five rounds of 512 frames after warmup using Falcor GPU events. Rows average views within each scene; Average weights scenes equally. Relative costs normalize the Average row by M0's time. Timings cover the AO pass, including sampling and reuse.}
\label{tab:cvm-gpu-time}
\begingroup
\small
\setlength{\tabcolsep}{4pt}
\renewcommand{\arraystretch}{1.12}
\begin{adjustbox}{max width=\linewidth,center}
\begin{tabular}{@{}lccccc@{}}
\toprule
\multirow{2}{*}{Scene} & \multicolumn{5}{c}{AO GPU time (ms/frame)} \\
\cmidrule(l){2-6}
 & M0 & M1 & M2 & M3 & M4 \\
\midrule
CartoonRoom & 0.258 & 0.285 & 0.285 & 0.280 & 0.280 \\
FirePlaceRoom & 0.189 & 0.242 & 0.242 & 0.232 & 0.233 \\
BistroInterior & 0.250 & 0.272 & 0.272 & 0.267 & 0.267 \\
BistroExterior & 0.390 & 0.406 & 0.406 & 0.405 & 0.404 \\
Sibenik & 0.198 & 0.238 & 0.238 & 0.229 & 0.229 \\
Sponza & 0.198 & 0.231 & 0.231 & 0.223 & 0.223 \\
Kitchen & 0.195 & 0.242 & 0.243 & 0.234 & 0.234 \\
MeasureOneF5 & 0.273 & 0.297 & 0.297 & 0.294 & 0.294 \\
\midrule
\textbf{Average} & 0.244 & 0.276 & 0.277 & 0.271 & 0.271 \\
Relative to M0 & 1.00$\times$ & 1.13$\times$ & 1.14$\times$ & 1.11$\times$ & 1.11$\times$ \\
\bottomrule
\end{tabular}
\end{adjustbox}
\endgroup
\end{table}

To encode the grouping, the joint method stores a 32-bit within-block pixel index for each resource element. At $64\times128\times128$, this mapping occupies 4 MiB, bringing the combined sampling and grouping resources to 12 MiB, independent of output resolution.

The CPU optimizations in \secref{sec:implementation} accelerate offline generation by approximately 88$\times$ in our single-threaded benchmark (\tabref{tab:cvm-m4-generation-cost}), with the largest gain from mapped-coordinate caching. All four implementations produce bitwise-identical outputs in this benchmark.
\begin{table}[!htbp]
\centering
\caption[Offline generation cost for M4.]{\textbf{Offline generation cost for M4.} Each cumulative stage retains all preceding optimizations from \secref{sec:implementation}, using one CPU thread and the same $F\times H\times W=32\times64\times64$ resource and 131,072 swap proposals. Speedups are relative to Baseline. Times cover the complete optimization call, including energy reevaluation, checkpointing, output, and logging, but exclude initialization.}
\label{tab:cvm-m4-generation-cost}
\begingroup
\small
\setlength{\tabcolsep}{4pt}
\renewcommand{\arraystretch}{1.1}
\begin{adjustbox}{max width=\linewidth,center}
\begin{tabular}{@{}lcc@{}}
\toprule
Implementation (cumulative) & Time (s) $\downarrow$ & Speedup $\uparrow$ \\
\midrule
Baseline & 628.51 & 1.00$\times$ \\
+ Mapped-coordinate caching & 46.04 & 13.65$\times$ \\
+ Group-pair caching & 12.89 & 48.76$\times$ \\
\textbf{+ SIMD evaluation} & \textbf{7.16} & \textbf{87.83}$\times$ \\
\bottomrule
\end{tabular}
\end{adjustbox}
\endgroup
\end{table}

\Needspace{4\baselineskip}
Generating the final $64\times128\times128$ M4 resource with $100N$ swap proposals takes about 96 minutes. This cost is incurred offline, and the same resource is reused across scenes and views.

\subsection{Application to Ray-Traced Shadows}
\label{sec:shadow}

We also apply the AO-optimized resources to ray-traced soft shadows in Bike at 4 spp, using the biased occlusion-point reuse estimator in the solid-angle domain~\cite{OccReuse26} without shadow-specific optimization (\figref{fig:cvm-shadow-bike_v1-4spp-all-methods}).

Joint optimization (M4) yields the lowest FLIP among the five configurations, with MSE below fixed-group STBN reuse (M1) but above fixed-group sample optimization (M3). This example suggests that resources optimized for AO can also improve the perceptual quality of shadows rendered with occlusion-point reuse.

\section{Discussion and Limitations}
\label{sec:discussion}
\begin{figure*}[!b]
\centering
\includegraphics[width=\textwidth]{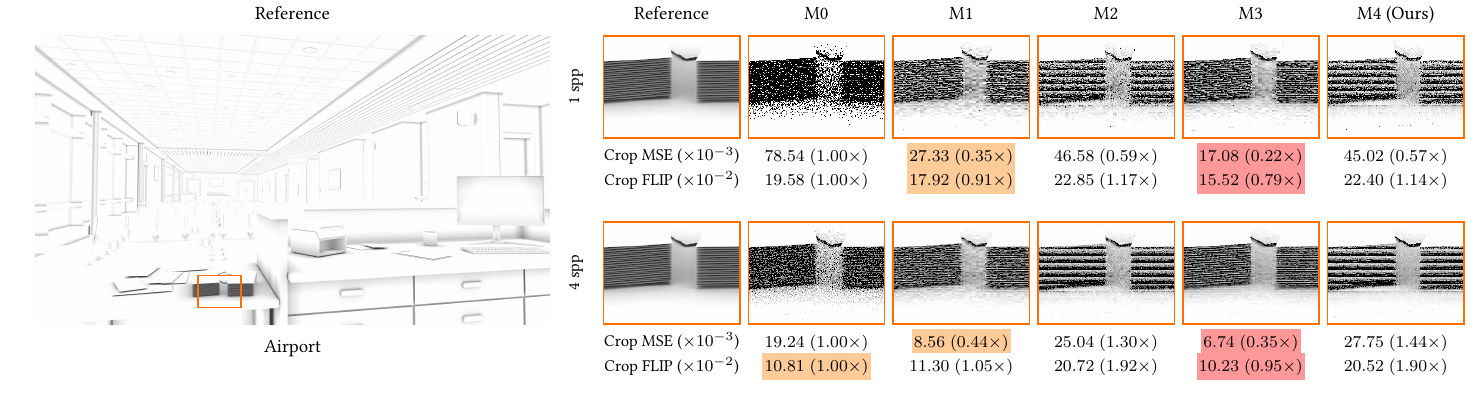}
\caption{\textbf{Failure on fine geometry in Airport.} Unfiltered AO at 1 spp (top) and 4 spp (bottom). Fixed-group variants M1 and M3 outperform joint grouping in this region. Errors are measured within the outlined crop; FLIP maps are computed at full resolution before crop averaging. Parentheses give ratios to M0 within each row. \captionkey{rankFirst}{Lowest} and \captionkey{rankSecond}{second-lowest} errors are highlighted for each metric.}
\label{fig:cvm-ao-failure-airport_v9-1spp-4spp}
\end{figure*}

Our results show that the sharing pattern should be part of the sampling design. Compact groups can achieve low pixelwise error while producing coherent residuals that persist through denoising. Fixed-group sample optimization (M3) and joint optimization (M4) yield distinct residual spectra at similar MSE (\secref{sec:residual-frequency}), while denoising reverses their input MSE ranking in the paired comparison (\secref{sec:denoising}). Together, these observations show why error structure matters alongside error magnitude, both for visual quality and for reconstruction.

\Needspace{3\baselineskip}
\textbf{Geometric compatibility.} Our objective models similarity in the sampling domain, independently of local geometry and receiver-dependent weights. This enables scene-independent resources, but leaves grouping unaware of geometric compatibility. Dispersed groups can span distinct surfaces or visibility discontinuities, where a source occluder may cease to be the first hit from another receiver. This violates the local consistency assumed by biased reuse (\secref{sec:background}). Densely layered geometry in Airport illustrates this limitation (\figref{fig:cvm-ao-failure-airport_v9-1spp-4spp}): joint grouping yields higher MSE and FLIP than the compact fixed-group variants in the marked region.

In the same region, fixed-group sample optimization (M3) still improves on the STBN baseline (M1), showing that our sample construction and optimization remain beneficial with compact grouping. This suggests augmenting the set-based objective with geometric compatibility constraints, or falling back to compact groups near discontinuities. Such extensions would need to balance decorrelation against the validity of reuse while preserving the low runtime cost of the precomputed resources.

\Needspace{4\baselineskip}
Our current method uses groups of 8 pixels. A promising direction for future work is to choose group sizes of 2, 4, or 8 according to local geometry. Smaller, compact groups near visibility discontinuities could mitigate local reuse failures, while larger groups in smooth regions preserve the sampling benefits of sharing, potentially improving overall AO quality.

\Needspace{6\baselineskip}
\section{Conclusion}

We have presented a blue-noise sampling method for AO with occlusion-point reuse~\cite{OccReuse26}. Our spatial and temporal energy model compares complete shared sample sets in the AO sampling domain. Offline optimization alternates value and grouping swaps to jointly determine sample-set placement and pixel grouping. Compared with fixed-group STBN reuse, our method yields fewer block-like artifacts, cleaner denoised results, and less visible flicker under camera motion, with the same primary-ray budget and comparable AO-pass GPU cost. These results highlight the value of jointly designing sample-set placement and sharing patterns to improve the visual quality of reuse.

{\small
\bibliographystyle{cvm}
\bibliography{ref}
}

\onecolumn
\appendix
\setcounter{figure}{0}
\setcounter{table}{0}
\renewcommand{\thefigure}{\thesection\arabic{figure}}
\renewcommand{\thetable}{\thesection\arabic{table}}
\renewcommand{\theHfigure}{appendix.\arabic{figure}}
\renewcommand{\theHtable}{appendix.\arabic{table}}
\section{Comparison under a 2 ms AO Budget}
\label{app:time-budget}

To complement the fixed-sample comparison, we evaluate the same configurations under a nominal 2 ms AO budget. Scenes, views, and metrics follow \secref{sec:setup}, with error ratios relative to M0 under the same budget and denoising state.

For each method and view, we accumulate $n_{\mathrm{acc}}=\max(1,\operatorname{round}(B/t_{\mathrm{AO}}))$ one-sample frames, where $B=2$ ms and $t_{\mathrm{AO}}$ is the measured 1 spp AO-pass GPU time. Rounding makes the estimated cost $n_{\mathrm{acc}}t_{\mathrm{AO}}$ an approximation to the budget. Color-only OptiX is applied after accumulation, with denoising cost excluded.

\begin{figure}[!htbp]
\centering
\includegraphics[width=\textwidth]{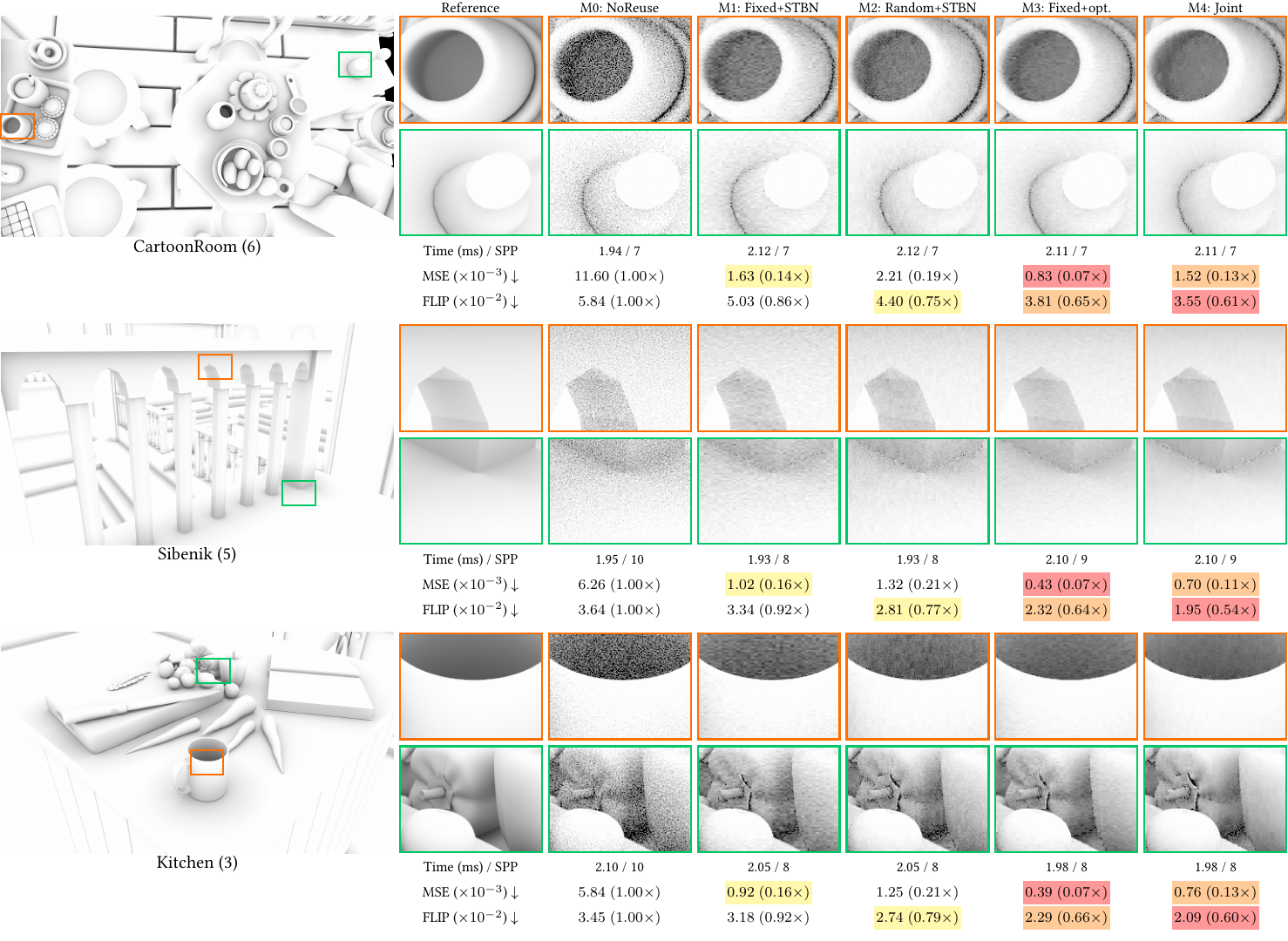}
\caption{\textbf{AO at a nominal 2 ms budget before denoising.} Time/SPP gives the estimated AO-pass duration and accumulated samples per pixel. Annotations report full-image MSE and FLIP, with ratios to M0 in parentheses. \captionkey{rankFirst}{Best}, \captionkey{rankSecond}{second-best}, and \captionkey{rankThird}{third-best} results are highlighted for each metric.}
\label{fig:cvm-2ms-native-three-views}
\end{figure}

The unfiltered results broadly preserve the trade-off observed at 1 spp (\figref{fig:cvm-2ms-native-three-views}, \tabref{tab:cvm-2ms-scene-table}). Fixed-group sample optimization (M3) yields the lowest mean MSE ratio in every scene. Joint optimization (M4) yields the lowest mean FLIP ratio except in BistroExterior, where the fixed-group variant is slightly better.

\begin{figure}[!htbp]
\centering
\includegraphics[width=\textwidth]{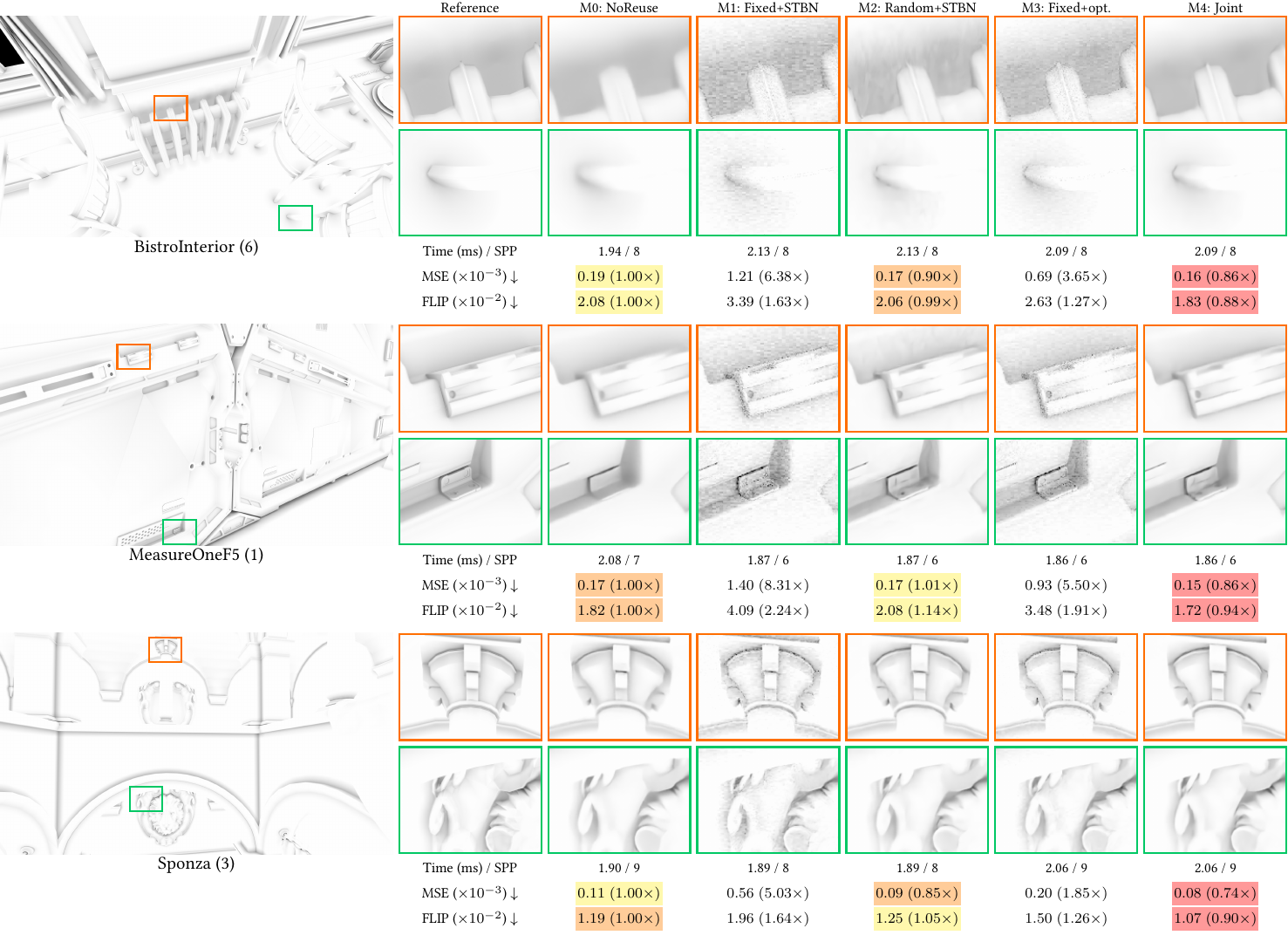}
\caption{\textbf{Denoised AO at a nominal 2 ms budget.} Color-only OptiX is applied after accumulation. Time/SPP reports AO-pass cost and sample count, excluding denoising. Annotations give full-image errors and ratios to denoised M0. \captionkey{rankFirst}{Best}, \captionkey{rankSecond}{second-best}, and \captionkey{rankThird}{third-best} results are highlighted for each metric.}
\label{fig:cvm-2ms-denoised-three-views}
\end{figure}

After denoising, joint optimization (M4) yields the lowest mean MSE and FLIP ratios in all 8 scenes (\figref{fig:cvm-2ms-denoised-three-views}, \tabref{tab:cvm-2ms-scene-table}).

\begin{table}[!htbp]
\centering
\caption{\textbf{AO error ratios at a nominal 2 ms budget.} Each entry averages per-view error ratios to M0 within a scene; Average weights scenes equally. The budget covers the AO pass only. \captionkey{rankFirst}{Lowest} and \captionkey{rankSecond}{second-lowest} ratios are highlighted among M1--M4 for each metric and denoising state.}
\label{tab:cvm-2ms-scene-table}
\begingroup
\setlength{\tabcolsep}{1.3pt}
\setlength{\fboxsep}{1pt}
\renewcommand{\arraystretch}{1.1}
\fontsize{8}{9.5}\selectfont
\begin{adjustbox}{max width=\linewidth,center}
\begin{tabular}{@{}l*{8}{c}@{\hspace{8pt}}*{8}{c}@{}}
\toprule
 & \multicolumn{8}{c}{Before denoising} & \multicolumn{8}{c}{After denoising} \\
\cmidrule(lr){2-9}\cmidrule(l){10-17}
\multicolumn{1}{c}{Scene} & \multicolumn{4}{c}{MSE $\downarrow$} & \multicolumn{4}{c}{FLIP $\downarrow$} & \multicolumn{4}{c}{MSE $\downarrow$} & \multicolumn{4}{c}{FLIP $\downarrow$} \\
\cmidrule(lr){2-5}\cmidrule(lr){6-9}\cmidrule(lr){10-13}\cmidrule(lr){14-17}
 & M1 & M2 & M3 & M4 & M1 & M2 & M3 & M4 & M1 & M2 & M3 & M4 & M1 & M2 & M3 & M4 \\
\midrule
CartoonRoom & \colorbox[RGB]{255,204,153}{\strut 0.18x} & \colorbox{white}{\strut 0.25x} & \colorbox[RGB]{255,153,153}{\strut 0.11x} & \colorbox{white}{\strut 0.19x} & \colorbox{white}{\strut 0.90x} & \colorbox{white}{\strut 0.81x} & \colorbox[RGB]{255,204,153}{\strut 0.71x} & \colorbox[RGB]{255,153,153}{\strut 0.68x} & \colorbox{white}{\strut 6.01x} & \colorbox[RGB]{255,204,153}{\strut 0.98x} & \colorbox{white}{\strut 3.03x} & \colorbox[RGB]{255,153,153}{\strut 0.79x} & \colorbox{white}{\strut 1.79x} & \colorbox[RGB]{255,204,153}{\strut 1.11x} & \colorbox{white}{\strut 1.38x} & \colorbox[RGB]{255,153,153}{\strut 0.94x} \\[2pt]
FirePlaceRoom & \colorbox[RGB]{255,204,153}{\strut 0.24x} & \colorbox{white}{\strut 0.33x} & \colorbox[RGB]{255,153,153}{\strut 0.15x} & \colorbox{white}{\strut 0.25x} & \colorbox{white}{\strut 0.95x} & \colorbox{white}{\strut 0.85x} & \colorbox[RGB]{255,204,153}{\strut 0.73x} & \colorbox[RGB]{255,153,153}{\strut 0.71x} & \colorbox{white}{\strut 6.35x} & \colorbox[RGB]{255,204,153}{\strut 0.96x} & \colorbox{white}{\strut 2.96x} & \colorbox[RGB]{255,153,153}{\strut 0.88x} & \colorbox{white}{\strut 1.77x} & \colorbox[RGB]{255,204,153}{\strut 1.06x} & \colorbox{white}{\strut 1.35x} & \colorbox[RGB]{255,153,153}{\strut 0.90x} \\[2pt]
BistroInterior & \colorbox[RGB]{255,204,153}{\strut 0.24x} & \colorbox{white}{\strut 0.32x} & \colorbox[RGB]{255,153,153}{\strut 0.17x} & \colorbox{white}{\strut 0.27x} & \colorbox{white}{\strut 0.91x} & \colorbox{white}{\strut 0.82x} & \colorbox[RGB]{255,204,153}{\strut 0.74x} & \colorbox[RGB]{255,153,153}{\strut 0.72x} & \colorbox{white}{\strut 4.65x} & \colorbox[RGB]{255,204,153}{\strut 0.91x} & \colorbox{white}{\strut 2.61x} & \colorbox[RGB]{255,153,153}{\strut 0.87x} & \colorbox{white}{\strut 1.64x} & \colorbox[RGB]{255,204,153}{\strut 1.04x} & \colorbox{white}{\strut 1.28x} & \colorbox[RGB]{255,153,153}{\strut 0.94x} \\[2pt]
BistroExterior & \colorbox[RGB]{255,204,153}{\strut 0.30x} & \colorbox{white}{\strut 0.43x} & \colorbox[RGB]{255,153,153}{\strut 0.23x} & \colorbox{white}{\strut 0.38x} & \colorbox{white}{\strut 0.92x} & \colorbox{white}{\strut 0.87x} & \colorbox[RGB]{255,153,153}{\strut 0.78x} & \colorbox[RGB]{255,204,153}{\strut 0.79x} & \colorbox{white}{\strut 4.10x} & \colorbox[RGB]{255,204,153}{\strut 0.97x} & \colorbox{white}{\strut 2.27x} & \colorbox[RGB]{255,153,153}{\strut 0.79x} & \colorbox{white}{\strut 1.47x} & \colorbox[RGB]{255,204,153}{\strut 1.04x} & \colorbox{white}{\strut 1.21x} & \colorbox[RGB]{255,153,153}{\strut 0.91x} \\[2pt]
Sibenik & \colorbox[RGB]{255,204,153}{\strut 0.25x} & \colorbox{white}{\strut 0.35x} & \colorbox[RGB]{255,153,153}{\strut 0.16x} & \colorbox{white}{\strut 0.27x} & \colorbox{white}{\strut 0.94x} & \colorbox{white}{\strut 0.84x} & \colorbox[RGB]{255,204,153}{\strut 0.74x} & \colorbox[RGB]{255,153,153}{\strut 0.71x} & \colorbox{white}{\strut 5.66x} & \colorbox[RGB]{255,204,153}{\strut 0.94x} & \colorbox{white}{\strut 2.53x} & \colorbox[RGB]{255,153,153}{\strut 0.79x} & \colorbox{white}{\strut 1.68x} & \colorbox[RGB]{255,204,153}{\strut 1.05x} & \colorbox{white}{\strut 1.28x} & \colorbox[RGB]{255,153,153}{\strut 0.91x} \\[2pt]
Sponza & \colorbox[RGB]{255,204,153}{\strut 0.26x} & \colorbox{white}{\strut 0.35x} & \colorbox[RGB]{255,153,153}{\strut 0.18x} & \colorbox{white}{\strut 0.28x} & \colorbox{white}{\strut 0.93x} & \colorbox{white}{\strut 0.85x} & \colorbox[RGB]{255,204,153}{\strut 0.74x} & \colorbox[RGB]{255,153,153}{\strut 0.72x} & \colorbox{white}{\strut 9.52x} & \colorbox[RGB]{255,204,153}{\strut 0.93x} & \colorbox{white}{\strut 3.89x} & \colorbox[RGB]{255,153,153}{\strut 0.78x} & \colorbox{white}{\strut 1.83x} & \colorbox[RGB]{255,204,153}{\strut 1.04x} & \colorbox{white}{\strut 1.41x} & \colorbox[RGB]{255,153,153}{\strut 0.88x} \\[2pt]
Kitchen & \colorbox{white}{\strut 0.17x} & \colorbox{white}{\strut 0.22x} & \colorbox[RGB]{255,153,153}{\strut 0.08x} & \colorbox[RGB]{255,204,153}{\strut 0.13x} & \colorbox{white}{\strut 0.93x} & \colorbox{white}{\strut 0.79x} & \colorbox[RGB]{255,204,153}{\strut 0.68x} & \colorbox[RGB]{255,153,153}{\strut 0.59x} & \colorbox{white}{\strut 11.87x} & \colorbox[RGB]{255,204,153}{\strut 1.13x} & \colorbox{white}{\strut 4.88x} & \colorbox[RGB]{255,153,153}{\strut 0.95x} & \colorbox{white}{\strut 2.55x} & \colorbox[RGB]{255,204,153}{\strut 1.25x} & \colorbox{white}{\strut 1.86x} & \colorbox[RGB]{255,153,153}{\strut 0.97x} \\[2pt]
MeasureOneF5 & \colorbox[RGB]{255,204,153}{\strut 0.21x} & \colorbox{white}{\strut 0.28x} & \colorbox[RGB]{255,153,153}{\strut 0.14x} & \colorbox{white}{\strut 0.23x} & \colorbox{white}{\strut 0.91x} & \colorbox{white}{\strut 0.81x} & \colorbox[RGB]{255,204,153}{\strut 0.73x} & \colorbox[RGB]{255,153,153}{\strut 0.69x} & \colorbox{white}{\strut 5.71x} & \colorbox[RGB]{255,204,153}{\strut 0.88x} & \colorbox{white}{\strut 3.22x} & \colorbox[RGB]{255,153,153}{\strut 0.83x} & \colorbox{white}{\strut 1.86x} & \colorbox[RGB]{255,204,153}{\strut 1.06x} & \colorbox{white}{\strut 1.48x} & \colorbox[RGB]{255,153,153}{\strut 0.94x} \\[2pt]
\midrule
\textbf{Average} & \colorbox[RGB]{255,204,153}{\strut 0.23x} & \colorbox{white}{\strut 0.31x} & \colorbox[RGB]{255,153,153}{\strut 0.15x} & \colorbox{white}{\strut 0.25x} & \colorbox{white}{\strut 0.92x} & \colorbox{white}{\strut 0.83x} & \colorbox[RGB]{255,204,153}{\strut 0.73x} & \colorbox[RGB]{255,153,153}{\strut 0.70x} & \colorbox{white}{\strut 6.73x} & \colorbox[RGB]{255,204,153}{\strut 0.96x} & \colorbox{white}{\strut 3.17x} & \colorbox[RGB]{255,153,153}{\strut 0.83x} & \colorbox{white}{\strut 1.82x} & \colorbox[RGB]{255,204,153}{\strut 1.08x} & \colorbox{white}{\strut 1.41x} & \colorbox[RGB]{255,153,153}{\strut 0.92x} \\[2pt]
\bottomrule
\end{tabular}
\end{adjustbox}
\endgroup
\end{table}

\FloatBarrier
\section{Generation Details}
\label{app:method-details}

We describe the construction for $m=8$, as used in our experiments. Each $4\times8$ pixel block contains four sharing groups and is processed by one 32-lane GPU wave, keeping occlusion-point reuse within the block.

\textbf{Initialization.} We initialize each group from an eight-point low-discrepancy template to provide well-distributed sampling coverage before optimization:
\begin{equation}
	\{v_j\}_{j=1}^{8}=\bigl\{
	(0,0),(\tfrac12,\tfrac12),(\tfrac34,\tfrac14),(\tfrac14,\tfrac34),(\tfrac38,\tfrac38),(\tfrac78,\tfrac78),(\tfrac58,\tfrac18),(\tfrac18,\tfrac58)\bigr\}.
	\label{eq:template}
\end{equation}
For each group, we draw an independent uniform shift $b\in[0,1)^2$ and set $u_j=(v_j+b)\bmod1$, componentwise. This randomizes the pattern across groups while preserving its relative arrangement in the periodic parameter domain. A random permutation assigns the 32 pixels in each block to four groups of eight. The swap operators in \secref{sec:search} redistribute the initialized sets without altering their contents. The fixed-group variant uses the same sample construction with compact $4\times2$ groups.

\textbf{Energy evaluation.} Spatial and temporal interactions use the shortest periodic displacements, with Gaussian weights truncated near $\epsilon=10^{-6}$. Each periodic neighbor is included once, including the half-period case for even dimensions. The energy sums count ordered pairs without neighborhood normalization. The generator also includes self-interactions, contributing a constant $N=FHW$ to each energy term. These constants are omitted from \eqref{eq:spatial} and \eqref{eq:temporal}, since they cancel in every energy difference.

\textbf{Optimization schedule.} We use $Q=100N$ proposals to generate the optimized resources in our experiments. At iteration $i\in\{1,\ldots,Q\}$, a proposal with $\Delta E<0$ is accepted; otherwise, it is accepted with probability $a_i=0.1(0.001)^{(i-1)/Q}$. Joint optimization alternates the two exchanges in \algref{alg:joint-optimization}, while the fixed-group variant uses the same total budget for value swaps alone. The full energy is recomputed every $N$ proposals and once at termination. We retain the final state for rendering.

\section{Additional Experimental Details}
\label{app:experimental-details}

\subsection{Scene Coverage}

The 54 static views comprise CartoonRoom (7), FirePlaceRoom (6), BistroInterior (6), BistroExterior (6), Sibenik (8), Sponza (9), Kitchen (6), and MeasureOneF5 (6), with view counts in parentheses. The 1 spp and nominal 2 ms comparisons use these same views.

\subsection{Temporal Accumulation}
\label{app:temporal-settings}

TAA uses a current-frame blend weight of 0.1 and a one-standard-deviation neighborhood clamp, with anti-flicker adjustment disabled. The first of 30 stationary warmup frames establishes history; subsequent frames use the stated blend weight. History is retained along the 300-frame Sibenik trajectory. Warmup frames are excluded from statistics and videos, and sampling advances continuously in both TAA-on and TAA-off runs.

\Needspace{6\baselineskip}
\subsection{Residual Spectrum Computation}
\label{app:residual-spectra}

The spectral analysis in \secref{sec:residual-frequency} uses the same $128\times128$ region of interest (ROI) in FirePlaceRoom~(1) for all five methods, with one unfiltered 1 spp frame per method. Let $e_k(p)=I_k(p)-I_{\mathrm{ref}}(p)$ be the signed residual at ROI pixel $p$, with linear AO images and reference clamped to $[0,1]$.

Using a separable periodic Hann window $w$, we compute the weighted mean and power spectral density (PSD) as
\begin{equation}
 \mu_k=\frac{\sum_p w(p)e_k(p)}{\sum_p w(p)},
 \qquad
 P_k(f)=\frac{\left|\mathcal F\{w(e_k-\mu_k)\}(f)\right|^2}{\sum_p w(p)^2},
 \label{eq:residual-psd}
\end{equation}
where $\mathcal F$ is the discrete Fourier transform and $f=(f_x,f_y)$ is spatial frequency in cycles/pixel. Weighted mean subtraction removes the direct-current (DC) component after windowing; the window reduces boundary leakage. We normalize $P_k$ by its mean over the full two-dimensional frequency grid. Radial curves average absolute or normalized power in 32 equal-width bins over $0<r\leq1/2$, excluding DC, where $r=\sqrt{f_x^2+f_y^2}$.

The low-, middle-, and high-frequency bands are $0<r\leq1/16$, $1/16<r\leq1/4$, and $r>1/4$, respectively. The high band includes corner frequencies beyond the radial plots' range. Band powers sum the absolute PSD within each band and divide by the ROI pixel count. The ROI MSE in \figref{fig:cvm-ao-spectrum-FirePlaceRoom-1-clamp-comparison} is measured before mean removal or windowing.

\end{document}